\documentclass[journal,twoside,web]{ieeecolor}
\usepackage{generic}

\usepackage{graphicx} \usepackage{amsmath}
\usepackage{amssymb}
\usepackage{subcaption}
\usepackage{cite}
\usepackage{xcolor}
 
\newtheorem{remark}{Remark}
\newtheorem{example}{Example}
\newtheorem{assumption}{Assumption}
\newtheorem{theorem}{Theorem}
\newtheorem{proposition}{Proposition}

\newcommand{\norm}[1]{\left\| #1 \right\|}

\newcommand{\cL}{\mathcal L}

\newcommand{\tn}[1]{{\textnormal{#1}}}
\newcommand{\subj}{\tn{subj.~to}}

\newcommand{\N}{\mathbb{N}}
\newcommand{\R}{\mathbb{R}}

\newcommand{\ud}{_}

\newcommand{\xit}{x\ud{i}(t)}

\newcommand{\ui}{u\ud{i}}

\newcommand{\T}{^\top}

\newcommand{\ellr}{\bar{\ell}}
\newcommand{\ellt}{\tilde{\ell}}

\newcommand{\Dyn}{F} 
\newcommand{\Dynd}{\tilde{\Dyn}}

\def\macropt/{{\texttt{MACROPT}}}

\usepackage{amsfonts}
\usepackage{algorithm,algorithmic}
\usepackage{hyperref}
\hypersetup{hidelinks}
\usepackage{textcomp}
\def\BibTeX{{\rm B\kern-.05em{\sc i\kern-.025em b}\kern-.08em
    T\kern-.1667em\lower.7ex\hbox{E}\kern-.125emX}}

\begin{document}
\title{Mean-Field Feedback Optimization for Large-Scale Stochastic Multi-Agent Systems}

\author{Gian Carlo Maffettone, Guido Carnevale, Giuseppe Notarstefano, and Mario di Bernardo
\thanks{{Gian Carlo Maffettone and Guido Carnevale contributed equally to the work (Corresponding authors: Giuseppe Notarstefano, Mario di Bernardo)}.}
\thanks{Gian Carlo Maffettone and Mario di Bernardo are with the Modeling and Engineering Risk and Complexity program, Scuola Superiore Meridionale, Naples, Italy (e-mails: {\tt\footnotesize{name.surname@unina.it}}).}
\thanks{Mario di Bernardo is also with the Department of Electrical Engineering and Information Technology, University of Naples Federico II, Naples, Italy.}
\thanks{Guido Carnevale and Giuseppe Notarstefano are with the Department of Electrical,  Electronic and Information Engineering,  Alma Mater Studiorum - Universit\`a di Bologna,  Bologna, Italy (e-mails: {\tt\footnotesize{name.surname@unibo.it}}).}}

\maketitle
\pagestyle{empty}
\thispagestyle{empty}

\begin{abstract}
This paper introduces mean-field feedback optimization, a framework for concurrently optimizing and controlling the collective behavior of large stochastic ensembles of dynamical systems. In contrast with classical feedback optimization approaches, we lift the agents' dynamics to the space of probability densities, obtaining a Fokker--Planck equation governing their collective evolution. We formulate an infinite-dimensional optimization problem at the macroscopic density level, which we solve via a gradient-based feedback controller steering the density dynamics toward stationary solutions. Using singular perturbation arguments, we establish global convergence of the closed-loop system under suitable assumptions. We also establish robustness properties with respect to some classes of perturbations affecting the macroscopic dynamics. The framework is illustrated on aggregation and density regulation tasks for stochastic swarms, both in the mean-field setting and in finite-agent deployments, where density estimation and spatial collocation provide micro-to-macro and macro-to-micro bridges.
\end{abstract}


\section{Introduction}
Feedback optimization refers to an increasingly popular approach in which a given plant is controlled while simultaneously optimizing a prescribed performance criterion, rather than performing these two tasks sequentially, see, e.g., the survey~\cite{hauswirth2021optimization}.
The real-time nature of feedback optimization and its intrinsic robustness properties (see~\cite{colombino2019online,lawrence2020linear,hauswirth2020timescale,bianchin2021time,chen2023online,belgioioso2024online,cothren2026online,bianchin2026feedback}) make it particularly appealing in many application domains, including power systems~\cite{dall2016optimal,menta2018stability,colot2024optimal}, multi-robot coordination~\cite{pichierri2024multi}, wind-farm control~\cite{huang2025sequential}, and pandemic control~\cite{bianchin2022novel}.

Within the multi-agent feedback optimization literature, the early reference~\cite{brunner2012feedback} proposes an approach based on saddle-point dynamics, whereas~\cite{terpin2022distributed} explores a partition-based scheme.
A distributed extremum-seeking scheme is proposed in~\cite{liu2024extremum}, while~\cite{behrendt2024distributed} focuses on an asynchronous scenario.
The cost-coupled optimization framework is addressed in~\cite{qin2023distributed} and~\cite{mehrnoosh2024distributed}, the constraint-coupled one in~\cite{qin2026distributed}, while~\cite{carnevale2023nonconvex} focuses on the so-called aggregative setting. In a similar vein, \cite{brumali2025distributed} proposes MACROPT, a distributed method that combines consensus-based learning of a macroscopic probabilistic model, obtained by aggregating agent-level kernels, with gradient-based optimization through microscopic agent coordination. 
However, the paper~\cite{brumali2025distributed} focuses only on optimization, neglecting possible local plant dynamics.

The above works all focus on settings with deterministic plant dynamics.
By contrast, stochastic feedback optimization has so far received only limited attention, and the available results can be regarded as preliminary steps in this direction.
In~\cite{bianchin2023online}, a data-driven control framework is proposed to regulate an unknown stochastic linear dynamical system toward solutions of a stochastic optimization problem.
In~\cite{carnevale2025almost}, almost sure convergence is established for stochastic plants admitting equilibria that are asymptotically stable in probability.
More recently, some works have explored the stochastic feedback optimization framework by providing convergence guarantees in expectation, see~\cite{he2025decision,tang2026separation,lauand2026online}. None of the previous solutions explicitly accounts for Fokker--Planck distribution dynamics of an ensemble of dynamical systems.

In parallel, a growing body of literature has investigated control and optimization problems at the level of probability densities, rather than at the level of individual agents. This line of research, often referred to as density control \cite{chen2023density, maffettone2025leader, maffettone2022continuification, sinigaglia2025robust} or mean-field control \cite{fornasier2014mean, nourian2012nash}, is particularly suited to large-scale stochastic systems, where the collective behavior of the population can be described by deterministic partial differential equations, typically of Fokker--Planck type. Such frameworks, being independent of the number of agents, offer a natural stage to tame the curse of dimensionality \cite{d2023controlling}, yielding setups that improve the analytical and computational tractability.

Within this framework, control objectives are naturally formulated in terms of functionals of the density, such as transport costs, entropy regularization terms, or distribution shaping objectives. For instance, in \cite{fueyo2026continuum} free-flow regimes are restored in vehicular traffic flow via model based macroscopic density feedback actions. The case in which only a subset of the cars in the flow are controlled is described in the overview \cite{delle2019autonomous}. Another closely related application field is shepherding; \cite{lama2024shepherding, lama2025nonreciprocal} study how a group of herders can steer a population of target agents toward a desired goal both at agent and density scale.

Density steering and swarm density control provide established methodological frameworks for this macroscopic perspective. The contributions \cite{chen2015optimal, chen2015optimalII} study minimum-energy steering of linear stochastic systems between prescribed probability distributions. In swarm robotics, \cite{bandyopadhyay2017probabilistic} develops probabilistic guidance based on inhomogeneous Markov chains, whereas \cite{eren2017velocity} constructs velocity fields using density estimates to achieve a commanded spatial distribution. These approaches illustrate how collective objectives can be translated into individual control actions through a macroscopic description. The works \cite{zheng2021transporting, zheng2022feedback} consider the design of density-feedback laws that steer robotic swarms toward a prescribed spatial distribution and analyze robustness to density estimation errors. A broader account of mean-field models and their applications to swarm coordination is provided in \cite{elamvazhuthi2020mean}.

From an optimization perspective, the seminal work in \cite{jordan1998variational} establishes a variational interpretation of the Fokker--Planck equation as a Wasserstein gradient flow of a free-energy functional. Optimal transport further provides tools for distribution steering: \cite{krishnan2025distributed} develops distributed online algorithms for transporting multi-agent populations to a target measure, while \cite{terpin2024dynamic} studies finite-horizon optimal control in probability spaces through dynamic programming and optimal transport.
Other recent contributions include robust model-predictive approaches to mean-field density regulation \cite{cui2024density}, and optimal-control formulations posed directly over probability densities \cite{albi2026second}. In our setting, the control field is not assumed to be a Wasserstein gradient flow of the performance functional.

Mean-field games and mean-field control constitute another closely related research direction. The foundational contributions \cite{huang2006large, lasry2007mean} address strategic interactions in large populations through consistency between individual decisions and the population distribution. Mean-field control instead considers a collective objective, as discussed in \cite{fornasier2014mean, nourian2012nash}. The present work adopts a collective objective and focuses specifically on the online optimization of stationary density-dependent performance.
Our aim is to establish convergence of the interconnection between the density dynamics and an optimization-based controller, rather than to characterize a Nash equilibrium or minimize a cumulative trajectory cost.

Despite these advances, the existing literature typically assumes that the target density is specified a priori or focuses on transient optimality. In contrast, scenarios in which the desired distribution arises as the optimizer of a given performance criterion, rather than being explicitly prescribed, have received comparatively less attention.

In this work, we propose a \emph{mean-field feedback optimization} framework.
We consider a large-scale multi-agent system with stochastic dynamics and adopt a continuification perspective \cite{maffettone2022continuification, nikitin2021continuation}, which is particularly natural in large-population regimes. In this context, where the agent-based dynamics do not converge to a steady-state due to stochasticity, we lift it to the distribution level for control design purposes, formulating an optimization problem in the space of densities rather than in the state space of the individual agents.
In the resulting infinite-dimensional setting, we design a gradient-based controller acting directly on the density so as to simultaneously control the density dynamics and steer the system toward stationary solutions of an optimization problem of interest.
Notably, and in analogy with finite-dimensional feedback optimization schemes, the proposed controller does not require knowledge of the steady-state density associated with the current control action.
Finally, by means of singular perturbation arguments in infinite-dimensional spaces, we establish global convergence towards stationary solutions of the corresponding optimization problem.
To the best of our knowledge, this is the first work that studies mean-field feedback optimization.

The rest of the paper is organized as follows.
Section~\ref{sec:introduction} introduces the framework of feedback optimization for stochastic multi-agent systems.
In Section~\ref{sec:mf_fo}, we perform the continuification of the problem, thus obtaining a mean-field feedback optimization framework.
In Section~\ref{sec:robustness}, we study the robustness properties of the proposed scheme.
Finally, in Section~\ref{sec:deployment}, we deploy our approach on a multi-agent system of finite size.
Section~\ref{sec:conclusions} closes the work.

\section{Mathematical preliminaries and problem statement}
\label{sec:introduction}

\subsection{Feedback optimization for stochastic MAS}
We consider stochastic multi-agent systems with $N \in \N$ agents whose (agent-based) dynamics reads as
\begin{align}\label{eq:microdynamics}
    \mathrm{d}\xit = f(\xit,\ui(t)) \,\mathrm{d}t + \sqrt{2D}\mathrm{d}W_i(t),\quad i=1, \dots, N,
\end{align}
where $x_i$ is the position of agent $i$ in some domain $\Omega$ that is either a simply connected bounded subset of $\mathbb{R}^m$ with Lipschitz boundary or the flat torus (when periodic boundary conditions are used), $u_i \in \R^{m}$  is an $m$-dimensional control input, $f: \Omega \times \R^m \to \R^m$ is the vector field of the agents, and $W_i$ is a standard Wiener process weighted by the constant diffusion coefficient $D>0$. We further assume the domain $\Omega$ is equipped with boundary conditions such that agents cannot escape it, i.e., periodic or reflective boundary conditions. In this work, we refer to the agent-based model \eqref{eq:microdynamics} as the \emph{microscopic dynamics}.

We are interested in feedback optimization approaches to deal with the control of~\eqref{eq:microdynamics}.
To motivate our framework, let us first consider the deterministic case, i.e. $D=0$, for which the dynamics become the classical $\dot x_i = f(x_i, u_i)$. The goal is to simultaneously perform control and optimization tasks, i.e., to design an optimization-based controller able to steer system~\eqref{eq:microdynamics} to a steady-state configuration being a solution to an optimization problem in the form
\begin{subequations}\label{eq:problem}
    \begin{align}
        \min_{\substack{x_1 \in \Omega,\dots,x_N\in \Omega\\u_1 \in \R^{m},\dots,u_N\in \R^{m}}} \: \: & \: \ell^{\text{micro}}(x_1,\dots,x_N) 
        \\
        \subj \: & \: x_1 = h_1(u_1), \dots,  x_N = h_N(u_N),
    \end{align}
\end{subequations}
where $\ell^{\text{micro}}: \Omega \times \dots \times \Omega \to \R$ is a given objective function, while each $h_i: \R^m \to \Omega$ is an \emph{equilibrium} or \emph{steady-state} function for agent $i$.
In this work we want to move further the above classical framework to capture two main features of the large-scale system in \eqref{eq:microdynamics}. First, we exploit the large-scale nature ($N\to\infty$) of the system by considering a \emph{macroscopic dynamics} involving the distribution of the agents' states. Second, we address the presence of the Wiener process $W_i$ which precludes the existence of a steady-state mapping.
For this reason, in this paper, we rely on a continuification approach.
Namely, we consider the limit as $N \to \infty$ thereby moving to a \emph{mean-field feedback optimization} framework in which exact stationary tractability is recovered by focusing on the density of the multi-agent system rather than on the individual microscopic behavior of the single agents.

\section{Mean-field feedback optimization}
\label{sec:mf_fo}

In this section, we use a continuification approach leading to a mean-field feedback optimization framework.
Then, we propose a gradient-based feedback to address it and state its theoretical properties.

\subsection{Model Continuification}

For large-scale swarms, i.e., $N\to\infty$, the dynamics \eqref{eq:microdynamics} can be recast into the Fokker--Planck equation \cite{gardiner2004handbook}
\begin{align}\label{eq:macro_dyn}
    \rho_t(x, t) + \nabla\cdot\left[\rho(x, t) f(x,u(x, t))\right] = D\nabla^2\rho(x, t),
\end{align}
where $\rho:\Omega\times\mathbb{R}_{\geq 0} \to\mathbb{R}_{\geq 0}$ is the probability density function describing the agents distribution in $\Omega$, $\nabla\cdot(\cdot)$ and $\nabla^2(\cdot)$ are the divergence and Laplacian operators, respectively. The subscript $t$ is used for partial time differentiation. In accordance with the microscopic dynamics \eqref{eq:microdynamics}, we assume the boundary condition
\begin{align}\label{eq:BCs_general}
        [D\nabla\rho(x, t) - \rho(x,t) f(x, u(x, t))]\cdot \hat{n} = 0,\quad &\mathrm{on} \,\partial\Omega
\end{align}
thus ensuring $\int_\Omega \rho(x,t) \,\mathrm{d}x$ is constant in time (mass conservation). Hence, without any loss of generality, we assume $\int_\Omega \rho(x,t) \,\mathrm{d}x = 1$ $\forall t\in\mathbb{R}_{\geq 0}$.  Boundary conditions \eqref{eq:BCs_general} are fulfilled, for instance, for periodic or reflective boundaries.

In the vein of feedback optimization, we assume \eqref{eq:macro_dyn} admits a globally exponentially stable configuration when choosing time-invariant velocity fields $\bar{u}(x)$. 
We formalize this property as follows by guaranteeing the existence of a \emph{steady-state density function} $h$ that describes these stationary densities.

Let $\mathcal{L}^2(\Omega;\R^m)$ denote the space of square-integrable vector fields from $\Omega$ to $\R^m$, endowed with the inner product $\langle v,w\rangle:=\int_\Omega v(x)\cdot w(x)\,\mathrm{d}x$; it is the Hilbert space in which we design our controller. Since \eqref{eq:macro_dyn} involves $\nabla\cdot[\rho f(x,u)]$, solutions are tacitly assumed to be regular enough (e.g., denoting $H^1(\Omega, \R^m)$ the first order Sobolev space associated to $\mathcal{L}^2(\Omega, \R^m)$,   $\rho(\cdot,t)\in H^1(\Omega)$ and $u(\cdot,t)\in H^1(\Omega;\R^m)$) for all the expressions below to be well defined.

\begin{assumption}[Existence of steady-states]\label{ass:steady_state_density}
    There exists { a steady-state mapping} $h: \mathcal{L}^2(\Omega;\R^m) \to \mathcal{L}^2(\Omega)$ such that, for every time-invariant velocity field $\bar{u} \in \mathcal{L}^2(\Omega;\R^m)$, it holds
    \begin{align}\label{eq:stazionarity}
        \nabla\cdot\left[h(\bar{u})(x) f(x,\bar{u}(x))\right] = D\nabla^2 [h(\bar{u})(x)],
    \end{align}
    for all $x \in \Omega$\footnote{The notation $h(u)$ indicates the density, while $h(u)(x)$ is the density value at $x\in\Omega$.}. Moreover $h$ is such that $\int_\Omega h\,\mathrm{d}x = 1$ and $h\geq0$ $\forall x \in\Omega$. Furthermore, for some $L_h>0$, it holds 
    \begin{align}
        \norm{h_u(u)} \leq L_h,\label{eq:lipschitz_h}
    \end{align} 
    for all $u \in \mathcal{L}^2(\Omega;\R^m)$. Note that $h_u$ has to be interpreted as a Fréchet derivative and $\Vert \cdot\Vert$ as its norm.
\end{assumption}

We now introduce an auxiliary system obtained by rewriting the macroscopic dynamics~\eqref{eq:macro_dyn} by considering an arbitrary time-invariant velocity field $\bar{u} \in \mathcal{L}^2(\Omega;\R^m)$. In singular perturbation theory, this system is typically referred to as \emph{boundary-layer} system and, in our framework, reads as
\begin{align}\label{eq:boundary_layer_system}
    \rho_t(x, t) + \nabla\cdot\left[\rho(x, t) f(x, \bar{u}(x))\right] = D\nabla^2\rho(x, t),
\end{align}
subject to the same boundary conditions of \eqref{eq:macro_dyn}.

Given Assumption~\ref{ass:steady_state_density}, defining the steady-state density $h$ (cf.~\eqref{eq:stazionarity}), in order to state the stability properties of the boundary-layer system, it is useful to rewrite it in error coordinates. Namely, defining $\epsilon(\cdot,t) = h(\bar{u})(\cdot) - \rho(\cdot, t)$, the error (boundary layer) dynamics reads
\begin{align}\label{eq:BL_system}
    \epsilon_t(x, t) + \nabla\cdot\left[\epsilon(x, t) f(x,\bar{u}(x))\right] = D\nabla^2\epsilon(x, t).
\end{align}

Then, we introduce the following functional 
\begin{align*}
U(\epsilon(\cdot, t)) = \frac{1}{2}\| \epsilon(\cdot, t)\|_2^2,         
\end{align*}
with $\|\cdot\|_2$ the $\mathcal{L}^2(\Omega)$-norm. 
To streamline the notation, from now on we denote $U(\epsilon)=U(\epsilon(\cdot, t))$ and consistently, write the time derivative along the trajectories of system~\eqref{eq:BL_system} as
\begin{align}\label{eq:U_derivative}
 U_t(\epsilon,\bar{u})= \!\int_\Omega \!\epsilon(x, t)\left(D\nabla^2\epsilon(x, t) \!-\! \nabla\!\cdot\!\left[\epsilon(x, t) f(x,\bar{u}(x))\right]\right)\mathrm{d}x,
\end{align}
{ where we considered $U_t(\epsilon, \bar{u}) = \int_\Omega \epsilon \epsilon_t \,\mathrm{d}x$ with \eqref{eq:BL_system} in hand. Note that, the second argument in $U_t$ is used to highlight that the time differentiation takes place along the system trajectories.}

We enforce the following assumption about system~\eqref{eq:BL_system}.
\begin{assumption}[Global exponential stability in $\mathcal{L}^2(\Omega)$]\label{ass:ges_steady_states}
There exists a constant $K>0$ such that, for every time-invariant control field $\bar{u}\in\mathcal{L}^2(\Omega;\mathbb{R}^m)$ and every admissible initial condition $\epsilon(\cdot,0)$, system~\eqref{eq:BL_system} satisfies
\begin{align}\label{eq:stability_condition}
       U_t(\epsilon,\bar{u}) \leq -K U(\epsilon).
    \end{align}
\end{assumption}

The combination of Assumptions \ref{ass:steady_state_density} and \ref{ass:ges_steady_states} guarantees the existence of a globally exponentially stable (in $\mathcal{L}^2(\Omega)$) steady-state solution for {the boundary-layer system} \eqref{eq:boundary_layer_system}, a customary set-up coming from finite-dimensional feedback optimization.

\subsection{Optimization Problem in the Density Space}

Having performed the continuification, { i.e. having lifted the microscopic dynamics into its corresponding Fokker-Plank distribution dynamics,} we focus on a corresponding infinite dimensional optimization problem in the density and control space.
Specifically, we consider the infinite-dimensional constrained optimization problem
\begin{subequations}\label{eq:problem_distribution}
    \begin{align}
        \min_{\rho, u} &\int_{\Omega} \ell(\rho(x))\,\mathrm{d}x
        \\
        \subj \: & \:\rho(x) = h(u)(x), \quad \forall x \in \Omega
    \end{align}    
\end{subequations}
where $\ell: \R_{\geq 0} \to \R$ is a given objective function associated to the agents' distribution. 
In order to design a control law able to steer the macrodynamics~\eqref{eq:macro_dyn} to a solution of problem~\eqref{eq:problem_distribution}, we plug the constraint in the cost function $\ell$, yielding an unconstrained version of~\eqref{eq:problem_distribution}, typically called \emph{reduced} optimization problem and described by
\begin{align}\label{eq:reduced_problem_distribution}
    \min_{u} &\int_{\Omega} \ell(h(u)(x))\,\mathrm{d}x.
\end{align}
To characterize these optimization problems in a compact way, we introduce the function
\begin{align}\label{eq:ell_h}
    \ellr(u) := \ell(h(u)(x)),
\end{align}
together with the reduced cost $J(u) := \int_\Omega \ellr(u(x))\,\mathrm{d}x$, so that problem~\eqref{eq:reduced_problem_distribution} reads $\min_u J(u)$. Throughout, $\ellr_u(u)\in\mathcal{L}^2(\Omega;\R^m)$ denotes the gradient of $J$ at $u$, so that $\Vert\ellr_u(u)\Vert_2$ refers to the whole cost\footnote{Derivatives with respect to the control field are understood in the Fréchet sense. We consider regularity such that standard chain rules apply. \label{fn:adjoint}For a scalar field $g\in\mathcal{L}^2(\Omega)$, we write $(g\,h_u(u))\T := h_u(u)^* g\in\mathcal{L}^2(\Omega;\R^m)$, where $h_u(u)^*$ denotes the adjoint of the Fréchet derivative $h_u(u)$ (and similarly for other sensitivities, e.g., $\tilde{h}_u$). Accordingly, $\ellr_u(u) := (\ell_h(h(u))\,h_u(u))\T$ is the gradient of the reduced cost $J$, and integrals of the form $\int_\Omega g\, h_u(u)\, w\,\mathrm{d}x$ denote the inner product $\langle g, h_u(u)[w]\rangle$.}.

\begin{assumption}\label{ass:cost}
    The reduced cost $J$ is bounded from below;     its gradient $\bar{\ell}_u$ is $L_J$-Lipschitz for some $L_J>0$ and
    $\ell_h$ is $L_\ell$-Lipschitz     for some $L_\ell > 0$. 
\end{assumption}
Note that $\ell$ can also depend explicitly on $x\in\Omega$, that is $\ell:\Omega\times\mathbb{R}_{\geq 0}\to\mathbb{R}$.

Then, we can address problem~\eqref{eq:reduced_problem_distribution} via gradient flow, yielding
\begin{align}\label{eq:not_implementable_controller}
    u_t(x, t) = -\gamma[(\ell_h (h(u))h_u(u))(x,t)]\T,
\end{align}
where $\gamma>0$ is a tuning parameter.
However, as customary in feedback optimization, we do not know the steady state density $h(u)(x, t)$ associated to the current $u(x, t)$ and, thus, the controller~\eqref{eq:not_implementable_controller} cannot be implemented.
Consequently, we replace the unavailable, steady-state information $h(u)(x, t)$ with the current density value $\rho(x,t)$, thus obtaining
\begin{align}\label{eq:controller}
    u_t(x, t) = -\gamma[(\ell_h (\rho)h_u(u))(x, t)]\T.
\end{align}
Indeed, as customary in feedback optimization, we assume that the \emph{sensitivity operator} $h_u(u)$ is available.

\subsection{Closed-loop System: Convergence Properties}

By combining the macrodynamics~\eqref{eq:macro_dyn} and the controller~\eqref{eq:controller}, we get the closed-loop system 
\begin{subequations}\label{eq:interconnected_system}
    \begin{align}
        \rho_t(x, t) & =- \nabla\cdot\left[\rho(x, t) f(x,u(x, t))\right] + D\nabla^2\rho(x, t)
        \label{eq:interconnected_system_density}
        \\
        u_t(x, t) &= -\gamma[(\ell_h (\rho)h_u(u))(x, t)]\T.\label{eq:ut}
    \end{align}
\end{subequations}

We can now state the following result.

\begin{theorem}\label{th:main}
    Let Assumptions~\ref{ass:steady_state_density}, \ref{ass:ges_steady_states}, and~\ref{ass:cost} hold and define 
    \begin{align}\label{eq:bar_gamma}
        \bar{\gamma} := \frac{K}{\frac{1}{4} (\sqrt{2}L_h + \sqrt{2}L_hL_\ell)^2 + 2L_h^2 L_\ell}.
    \end{align}
Assume system~\eqref{eq:interconnected_system} admits a global admissible and sufficiently regular solution. 
    Then, for all $\gamma \in (0,\bar{\gamma})$, the trajectories of system~\eqref{eq:interconnected_system} satisfy 
    \begin{align}
        \lim_{t\to\infty} \| h(u)(\cdot, t)-\rho(\cdot, t)\|_2 = 0, \quad \lim_{t\to\infty} \| \ellr_u(u(\cdot, t))\|_2 = 0,
    \end{align}
    for all admissible initial densities $\rho(\cdot,0)\in\mathcal{L}^2(\Omega)$ and all $u(\cdot,0)\in\mathcal{L}^2(\Omega;\R^m)$.
\end{theorem}
\begin{proof}
    First of all, let us rewrite~\eqref{eq:interconnected_system} by using the error coordinate $\epsilon(x,t) = h(u)(x, t) - \rho(x, t)$.
    In light of~\eqref{eq:stazionarity}, we get 
    \begin{subequations}\label{eq:interconnected_system_error}
        \begin{align}
            \epsilon_t(x, t) = &- \nabla\cdot\left[\epsilon(x, t) f(x,u(x, t))\right] + D\nabla^2\epsilon(x, t) \nonumber\\&+ h_t(u)(x, t),
            \label{eq:interconnected_system_error_density}\\
            u_t(x, t) &= -\gamma[(\ell_h (\rho)h_u(u))(x, t)]\T.\label{eq:ut_error}
        \end{align}
    \end{subequations}
    We note that, differently from the boundary-layer system~\eqref{eq:BL_system}, 
    system~\eqref{eq:interconnected_system_error_density} also contains the drift term $+h_t(u)(x, t)$ due to the fact that $u(x,t)$ is not time-invariant.
    For this reason, with a slight abuse of notation, we adapt the definition~\eqref{eq:U_derivative} to system~\eqref{eq:interconnected_system_error_density}, namely
    \begin{align}\label{eq:U_t}
        U_t(\epsilon,u) &= \!\int_\Omega \!\epsilon(x, t)\left(D\nabla^2\epsilon(x, t) \!-\! \nabla\!\cdot\!\left[\epsilon(x, t) f(x,{u}(x, t))\right]\right)\mathrm{d}x
        \notag\\
        &\hspace{.4cm} 
        + \int_\Omega\!\epsilon(x, t) h_t(u)(x, t)\mathrm{d}x.
    \end{align}
    By observing the boundary-layer system~\eqref{eq:BL_system} and the stability condition~\eqref{eq:stability_condition} in Assumption~\ref{ass:ges_steady_states}, 
    we can bound the first term in the right-hand side of~\eqref{eq:U_t} and write
    \begin{align}
        U_t(\epsilon,u) \leq -K U(\epsilon) + \int_\Omega (\epsilon\, h_u(u) u_t)(x, t)\,\mathrm{d}x,
    \end{align}
    where we also computed $h_t = h_u u_t$ in the second term by using the chain rule. Substituting $u_t$ from \eqref{eq:ut} and dropping explicit dependence on space $x$ and time $t$, we get 
    \begin{align}
        U_t(\epsilon,u) \leq -K U(\epsilon) -\gamma \int_\Omega \epsilon\, h_u(u) (\ell_h(\rho)h_u(u))\T\,\mathrm{d}x.
    \end{align}
    Adding and subtracting $\gamma\int_\Omega \epsilon h_u(u) (\ell_h(h)h_u(u))\T = \gamma\int_\Omega \epsilon h_u(u)\ellr_u(u)\T$ in the integrand (see~\eqref{eq:ell_h}), we get
    \begin{align}
        U_t(\epsilon,u) \leq &-K U(\epsilon) -\gamma \int_\Omega \epsilon\, h_u(u)\ellr_u(u)\T\,\mathrm{d}x
        \nonumber\\&+\gamma \int_\Omega \epsilon\, h_u(u) \left[(\ell_h(h(u)) - \ell_h(\rho))h_u(u)\right]^\top\,\mathrm{d}x.
        \label{eq:U_t_bound}
    \end{align}

   Now, we introduce a Lyapunov function to handle subsystem~\eqref{eq:ut_error}, namely
        \begin{align}
            W(u(\cdot,t)) &:= \int_\Omega \ellr(u(x, t))\,\mathrm{d}x.
        \end{align}
    As done with $U$, to streamline the notation, from now on we denote $W(u)=W(u(\cdot, t))$ and consistently write the time derivative along the trajectories of system~\eqref{eq:ut_error} as
    \begin{align}\label{eq:W_derivative}
     W_t(\epsilon,u)= -\gamma\int_\Omega \ellr_u (u)((\ell_h (\rho)h_u(u))(x, t))\T\mathrm{d}x.
    \end{align}
    Then, differentiating $W$ in time along the trajectories of system~\eqref{eq:ut_error} and
    adding and subtracting $\gamma \int_\Omega \ellr_u(u)\ellr_u(u)\T \,\mathrm{d}x = \gamma \int_\Omega \ellr_u(u) (\ell_h(h(u))h_u(u))\T\,\mathrm{d}x$, we get
    \begin{align}
         W_t(\epsilon,u)
        = &-\gamma\int_\Omega  \ellr_u(u)\ellr_u(u)\T  \,\mathrm{d}x  \nonumber\\&+\gamma\int_\Omega \ellr_u(u)  \left[(\ell_h(h(u)) -  \ell_h(\rho))h_u(u)\right]^\top \,\mathrm{d}x.
        \label{eq:W_t_bound}
    \end{align}
    
    Now, to properly combine the result~\eqref{eq:U_t_bound} and~\eqref{eq:W_t_bound} and assess the convergence properties of system~\eqref{eq:interconnected_system_error}, we introduce a composite Lyapunov functional defined as
    \begin{align}\label{eq:V_def}
        V(\epsilon,u) := U(\epsilon) + W(u),
    \end{align}
    and its time derivative along the trajectories of system~\eqref{eq:interconnected_system_error} as
    \begin{align}\label{eq:Vt_derivative}
        V_t(\epsilon,u) = U_t(\epsilon,u) + W_t(\epsilon,u).
    \end{align}
    
    In detail, we use the bound on $h_u$ (cf.~\eqref{eq:lipschitz_h} in Assumption~\ref{ass:steady_state_density}), the bounds on $U_t(\epsilon,u)$ (cf.~\eqref{eq:U_t_bound}) and $W_t(\epsilon,u)$ (cf.~\eqref{eq:W_t_bound}), and the Lipschitz continuity of $\ell_h$ (cf. Assumption~\ref{ass:cost}) to bound~\eqref{eq:Vt_derivative} as
    
    \begin{align}
        V_t(\epsilon,u) 
        \leq 
        &-K U(\epsilon)
        + \gamma L_h \Vert \epsilon \Vert_2\Vert \bar{\ell}_u(u) \Vert_2 
        \notag\\&+  \gamma L_h^2 L_\ell \Vert \epsilon \Vert_2\Vert h(u) - \rho \Vert_2 
        \notag\\
        &
        -\gamma \|\ellr_u(u)\|_2^2
        + \gamma L_\ell L_h \norm{\ellr_u(u)}_2 \Vert h(u)-\rho\Vert_2,\label{eq:V_t}
    \end{align}
    where we also applied Cauchy-Schwarz inequality.
    Noting that $ h(u)-\rho =  \epsilon $, we rewrite~\eqref{eq:V_t} as
    \begin{align}
        V_t(\epsilon,u) \leq &(-K+\gamma 2L_h^2 L_\ell)U(\epsilon) -\gamma \|\ellr_u(u)\|_2^2 \notag\\ &+\gamma L_h \sqrt{2U} \Vert \ellr_u(u) \Vert_2 +\gamma L_\ell L_h \sqrt{2U} \Vert \ellr_u(u) \Vert_2.\label{eq:V_t_2}
    \end{align}
    
    Hence, we can reformulate the right-hand side of~\eqref{eq:V_t_2} as the quadratic form
    \begin{align} \label{eq:quadratic_form}
        V_t(\epsilon,u) \leq -\begin{bmatrix}
            \Vert \ellr_u(u)\Vert_2\\ \sqrt{U(\epsilon)}
        \end{bmatrix}^\top Q(\gamma)
        \begin{bmatrix}
            \Vert \ellr_u(u)\Vert_2\\ \sqrt{U(\epsilon)}
        \end{bmatrix},
    \end{align}
    where 
    \begin{align}\label{eq:matrix_Q}
        Q(\gamma) = \begin{bmatrix}
            \gamma & -\frac{\gamma}{2}(\sqrt{2}L_h+ \sqrt{2}L_\ell L_h)
            \\
            -\frac{\gamma}{2}(\sqrt{2}L_h+ \sqrt{2}L_hL_\ell) & K-2\gamma L_h^2 L_\ell
        \end{bmatrix}.
    \end{align}
    Thus, to ensure stability, we need the matrix $Q(\gamma) = Q(\gamma)\T \in \R^{2\times 2}$ to be positive definite, that is
    \begin{align}
        \begin{cases}
        \gamma > 0
        \\
        \gamma K - 2\gamma^2  L_h^2 L_\ell -\frac{\gamma^2}{4} (\sqrt{2}L_h + \sqrt{2}L_h L_\ell)^2 >0,
        \end{cases}
    \end{align}
    which is satisfied for  $\gamma \in (0,\bar{\gamma})$ (see~\eqref{eq:bar_gamma}).
    With this choice of $\gamma$ and by denoting with $q > 0$ the smallest eigenvalue of $Q(\gamma)$, we can further bound~\eqref{eq:V_t_2} as 
    \begin{align}\label{eq:V_monotony}
        V_t(\epsilon,u) \leq -q\left(\Vert \ellr_u(u)\Vert_2^2 + U(\epsilon)\right).
    \end{align}
    Hence, $V$ decreases along the system trajectories as long as $\Vert \ellr_u(u) \Vert_2^2$ and $\Vert \epsilon\Vert_2^2$ are not both zero. Since $U\geq 0$ and $W=J(u)$ is bounded from below (Assumption~\ref{ass:cost}), $V$ is also bounded from below. Integrating the previous inequality then yields
    \begin{align}\label{eq:integrability}
        \int_0^\infty\big(\Vert\ellr_u(u(\cdot,t))\Vert_2^2+U(\epsilon(\cdot,t))\big)\,\mathrm{d}t<\infty.
    \end{align}

    Moreover, as a consequence of the descent lemma \cite[Lemma 48]{bolte2010characterizations} and thanks to Assumption~\ref{ass:cost}\footnote{In particular, $J(v)\leq J(u) + \langle\nabla J, v-u\rangle+\frac{L_J}{2}\Vert v-u\Vert_2^2$. We can choose $v = u-\frac{1}{L_J}\nabla J$.}, it holds
    \begin{align}
        \|\bar\ell_u(u(\cdot,t))\|_2^2 &\leq 2L_J(J(u(\cdot,t))-\inf J)
        \notag\\
        &\leq 2L_J(V(\epsilon(\cdot,0),u(\cdot,0))-\inf J),
    \end{align}
    where the second inequality follows from $J(u(\cdot,t))\leq V(\epsilon(\cdot,t),u(\cdot,t))\leq V(\epsilon(\cdot,0),u(\cdot,0))$ (see the definition of $V$ in~\eqref{eq:V_def} and its monotony ensured by~\eqref{eq:V_monotony}).  Hence, $\bar\ell_u(u)$ is uniformly bounded. 

    Furthermore, from the controller dynamics \eqref{eq:ut}, adding and subtracting $\gamma\ell_h(h(u))$ yields
    \begin{align}
        u_t={}&-\gamma\bar\ell_u(u)-\gamma \left[ \left(\ell_h(\rho)-\ell_h(h(u)) \right)h_u(u) \right]^\top.
    \end{align}
    Taking the $\mathcal{L}^2$ norm, applying the triangular inequality, Assumption~\ref{ass:steady_state_density} and Assumption~\ref{ass:cost}, we obtain
    \begin{align}\label{eq:u_t_proof}
        \| u_t(\cdot,t)\|_2 \leq \gamma (\|\bar\ell_u(u(\cdot,t))\|_2 + L_hL_\ell \|\epsilon(\cdot,t)\|_2).
    \end{align}
    By~\eqref{eq:V_def} and~\eqref{eq:V_monotony}, we have that $U(\epsilon(\cdot,t)) \leq V(\epsilon(\cdot,0),u(\cdot,0))-\inf J$ and $J$ is bounded from below (cf. Assumption~\ref{ass:cost}). Hence, both terms on the right-hand side of~\eqref{eq:u_t_proof} are uniformly bounded and, thus, $\|u_t\|_2\leq C$ for some $C>0$. Consequently, using again the Lipschitz continuity of $\bar\ell_u$ for all $t\geq s\geq 0$, we get
    \begin{align}
        \|\bar\ell_u(u(\cdot,t)) - \bar\ell_u(u(\cdot,s)) \|_2 &\leq L_J \| u(\cdot,t)-u(\cdot,s)\|_2 \notag\\ &\leq L_J C(t-s).
   \end{align}
   Thus $\bar\ell_u(u)$ is Lipschitz continuous in time. Together with its uniform boundedness, this implies that $\Vert \bar\ell_u(u)\Vert_2^2$ is uniformly continuous. Therefore, Barbalat's lemma yields 
   \begin{align}
       \lim_{t\to\infty}\|\bar\ell_u(u(\cdot,t)) \|_2 = 0.
   \end{align}
   
   Finally, from \eqref{eq:U_t_bound} and Young's inequality, we obtain (dropping time dependence)
   \begin{align}
       U_t(\epsilon,u) \leq -\frac{\hat{K}}{2} U(\epsilon) + \frac{\gamma^2L_h^2}{\hat{K}} \|\bar\ell_u(u) \|_2^2,
   \end{align}
   where $\hat{K} = K-2\gamma L_h^2L_\ell >0$. Since $\|\bar\ell_u(u) \|_2^2$ is integrable over $[0, \infty)$ (see \eqref{eq:integrability}), the comparison principle gives $U(\epsilon(\cdot, t))\to0$, completing the proof.
\end{proof}

\begin{remark}[Asymptotic stationarity]
    { Theorem~\ref{th:main} establishes that the \(L^2\)-norm of the gradient of the reduced cost asymptotically vanishes. Consequently, every strong accumulation point \(u^\star\) of the control trajectory is a stationary point of \eqref{eq:reduced_problem_distribution}, i.e., \(\bar\ell_u(u^\star)=0\) almost everywhere in \(\Omega\), by continuity of \(\bar\ell_u\). Moreover, along any sequence \(t_k\to\infty\) such that \(u(\cdot,t_k)\to u^\star\) in \(\mathcal{L}^2(\Omega;\mathbb R^m)\), it holds that \(\rho(\cdot,t_k)\to h(u^\star)\) in \(\mathcal{L}^2(\Omega)\).}
\end{remark}
\begin{remark}
    Convergence is ensured if the time scales of the plant and controller are sufficiently separated. This is guaranteed if the control gain $\gamma$ is such that $0<\gamma<\bar{\gamma}$ with $\bar{\gamma}$ defined in \eqref{eq:bar_gamma} and scaling linearly with $K$, the rate of convergence of the plant to its steady-state. Hence, the faster the plant, the faster the dynamics of the control can be made. Conversely, since $L_h$ appears in the denominator of~\eqref{eq:bar_gamma}, the more sensitive the plant is to changes in the control input (i.e., the larger $L_h$ is), the slower the controller should be. The same comment applies to $L_\ell$, which is the Lipschitz constant of $\ell_h$, the derivative of the cost with respect to the density.
\end{remark}

{
\begin{remark}[Parametrized inputs]\label{rem:parametrized}
    The framework applies verbatim when the velocity field is parametrized as $u=\mathcal{G}(v)$, for some decision variable $v$ and a given map $\mathcal{G}$. In this case, the steady-state map is regarded as a function of $v$, Assumptions~\ref{ass:steady_state_density}--\ref{ass:cost} are required with $v$ in place of $u$ (so that, e.g., $L_h$ bounds the derivative $h_v$ of $h$ with respect to $v$), and the controller~\eqref{eq:controller} is implemented on $v$, namely, $v_t(x,t)=-\gamma[(\ell_h(\rho)h_v(v))(x,t)]\T$. Theorem~\ref{th:main} then guarantees convergence towards stationary points of $\int_\Omega\ell(h(v)(x))\,\mathrm{d}x$ with respect to $v$.
\end{remark}
}

\subsection{Application of the proposed framework}\label{sec:example_macro}

Here, we give an example demonstrating how to use our framework for (i) aggregation and (ii) density regulation of a large set of stochastic single integrators.

\subsubsection{Theoretical setup}
We consider the flat torus $\Omega = \mathbb{T}^d:=[-\pi, \pi]^d$ with periodic boundary conditions, and the following microscopic dynamics
\begin{align}
    \mathrm{d}x_i(t) = u_i(t)\,\mathrm{d}t + \sqrt{2D}\,\mathrm{d}W_i(t), \quad i=1, \dots,N.
\end{align}
For $N\to\infty$, the system is recast into the Fokker--Planck dynamics 
\begin{align}\label{eq:ls_single_integrators}
    \rho_t(x, t) + \nabla\cdot\left[\rho(x, t) u(x, t)\right] = D\nabla^2\rho(x, t),
\end{align}
resembling \eqref{eq:macro_dyn} with $f(x, u) = u$. The system is equipped with periodic boundary conditions. 

We first look at the system's steady-states.  
\begin{proposition}\label{th:ss_existence}
    System \eqref{eq:ls_single_integrators} subject to boundary conditions \eqref{eq:BCs_general} on the torus $\Omega$ and a time invariant input $u(x, t) = \bar{u}(x) = -\nabla\phi(x)$, admits the steady-state solution 
    \begin{align}\label{eq:ss_density}
        h(\phi)(x) = \bar{\rho}(x) = A\,\mathrm{exp} \left[-\frac{\phi(x)}{D}\right],
    \end{align}
    with
    \begin{align}\label{eq:A}
    A = \frac{1}{\int_{\Omega}\mathrm{exp}[-\phi(x)/
    D]\,\mathrm{d}x}.
\end{align}
\end{proposition}
\begin{proof}
    To compute steady-state solutions of \eqref{eq:ls_single_integrators}, we fix $\rho_t =  0$ and $u(x, t) = \bar{u}(x) = -\nabla\phi(x)$\footnote{Expressing the control input as the gradient of the potential $\phi$ is equivalent to considering control inputs such that $\nabla\times u = 0$. On the flat torus, this is true up to an arbitrary constant.}. This yields
\begin{align}\label{eq:equilibrium_cond}
    \nabla\cdot\left[\bar{\rho}(x) \nabla\phi(x)+ D\nabla\bar{\rho}(x)\right] = 0.
\end{align}
Following \cite{gardiner2004handbook}, the previous relation is fulfilled if\footnote{Note that this is only a sufficient condition. Below, we prove that the system globally converges towards the steady-state solution we find.}
\begin{align}
    \frac{\nabla\bar{\rho}(x)}{\bar{\rho}(x)} = -\frac{\nabla \phi(x)}{D}.
\end{align}
This is analogous to 
\begin{align}
    \nabla\left[\log(\bar{\rho}(x))\right] = -\frac{\nabla \phi(x)}{D}.
\end{align}
The previous relation is fulfilled if
\begin{align}
    \log(\bar{\rho}(x)) = -\frac{\phi(x)}{D} + B,
\end{align}
where $B$ is an arbitrary constant. Applying the exponential at both members, we recover the steady-state density profile in \eqref{eq:ss_density}, where $A$ is an arbitrary constant that can be finally set to ensure $\bar{\rho}$ integrates to 1. Its expression is given in \eqref{eq:A}.
\end{proof}

We now assess stability of the steady-state solution \eqref{eq:ss_density}. To this aim, we use the error function $\epsilon = h - \rho$,
which allows us to equivalently rewrite~\eqref{eq:macro_dyn} as
\begin{align}
    \epsilon_t(x, t) = &-\nabla\cdot\left[\bar{\rho}(x)\nabla\phi(x) + D\nabla\bar{\rho}(x)\right] + D\nabla^2\epsilon(x, t) \notag\\&+ \nabla\cdot\left[\epsilon(x, t)\nabla\phi(x)\right]
    \notag\\
    = &D\nabla^2\epsilon(x, t) + \nabla\cdot\left[\epsilon(x, t)\nabla\phi(x)\right],\label{eq:err_dyn}
\end{align}
where we applied \eqref{eq:equilibrium_cond}. The error dynamics is subject to boundary conditions that can be recovered from \eqref{eq:BCs_general}.
\begin{proposition}\label{th:stability_time_invariant}
    Assume to be on the torus $\Omega$. If 
    \begin{align}\label{eq:cond_stab}
        \Vert \nabla^2\phi(\cdot) \Vert_\infty < 2DK_{\mathrm{pw}},
    \end{align}
    where $K_{\mathrm{pw}}$ is the Poincaré--Wirtinger constant of $\Omega$ (i.e., the largest constant such that $\|\nabla g\|_2^2\geq K_{\mathrm{pw}}\|g\|_2^2$ for all zero-mean $g$), and $\rho(\cdot,0)$ is a probability density, then $\epsilon$ globally exponentially converges to 0 in $\mathcal{L}^2(\Omega)$ (thus \eqref{eq:err_dyn} satisfies Assumption~\ref{ass:ges_steady_states}).
\end{proposition}
\begin{proof}
    We use the Lyapunov functional $U(\epsilon(\cdot,t)) = \frac{1}{2}\|\epsilon(\cdot,t)\|_2^2$ and, differentiating it in time along the trajectories of system~\eqref{eq:err_dyn}, we obtain
    \begin{align}
        U_t(\epsilon,\phi)= 
        &D\int_{\Omega} \epsilon(x, t)\nabla^2\epsilon(x, t) \,\mathrm{d}x \notag\\&+ \int_{\Omega} \epsilon(x, t) \nabla\cdot\left[\epsilon(x, t)\nabla\phi(x)\right]\,\mathrm{d}x,
        \label{eq:Vt}
    \end{align}
    in which we used the same notation used in the proof of Theorem~\ref{th:main}. For the first term at the right-hand side, it holds
    \begin{align}
        D\int_{\Omega} \epsilon(x, t)\nabla^2\epsilon(x, t) \,\mathrm{d}x 
        &= D\int_{\Omega} \epsilon(x, t)\nabla\cdot[\nabla \epsilon(x, t)] \,\mathrm{d}x 
        \notag\\
        &= - D \int_{\Omega} [\nabla \epsilon(x, t)]^2 \,\mathrm{d}x 
        \notag\\
        &= -D\Vert \nabla \epsilon(\cdot, t)\Vert_2^2
        \notag\\
        &
        \leq - D K_{\mathrm{pw}} \Vert \epsilon(\cdot, t) \Vert_2^2,
        \label{eq:bound1}
    \end{align}
    where we used integration by parts (boundary terms are zero due to boundary conditions) and the Poincaré--Wirtinger inequality with constant $K_{\mathrm{pw}}$ (note that $\epsilon$ integrates to 0 by construction). Moreover, using vectorial identities and applying integration by parts twice to the second term at the right-hand side of \eqref{eq:Vt}, yields
    \begin{align}
        \int_{\Omega} \epsilon(x, t) \nabla\cdot&\left[\epsilon(x, t)\nabla\phi(x)\right]\,\mathrm{d}x 
        \notag\\ &=- \int_{\Omega} \epsilon(x, t) \nabla \epsilon(x, t) \cdot \nabla\phi(x)\,\mathrm{d}x 
        \notag\\
        &
        = -\frac{1}{2}\int_{\Omega} \nabla (\epsilon^2(x, t)) \cdot\nabla\phi(x)\,\mathrm{d}x 
        \notag\\
        &= \frac{1}{2} \int_{\Omega} \epsilon^2(x, t) \nabla\cdot(\nabla\phi(x))\,\mathrm{d}x 
        \notag\\
        &= \frac{1}{2} \int_{\Omega} \epsilon^2(x, t) \nabla^2\phi(x)\,\mathrm{d}x.\label{eq:bound_2}
    \end{align}
    Thus we can establish the bound 
    \begin{align}\label{eq:bound2}
        \frac{1}{2}\left\vert \int_{\Omega} \epsilon^2(x, t) \nabla^2\phi(x)\,\mathrm{d}x\right\vert \leq &\frac{1}{2}\int_{\Omega} \vert \epsilon^2(x, t) \nabla^2\phi(x)\vert\,\mathrm{d}x \notag\\=& \frac{1}{2}\Vert \epsilon^2(\cdot, t) \nabla^2\phi(\cdot)\Vert_1 \notag\\\leq &\frac{1}{2}\Vert \epsilon(\cdot, t)\Vert_2^2 \Vert \nabla^2\phi(\cdot)\Vert_\infty,
    \end{align}
    where we applied the definition of $\mathcal{L}^1(\Omega)$-norm and H\"older's inequality. 

    Using \eqref{eq:bound1} and \eqref{eq:bound2} into \eqref{eq:Vt}, yields
    \begin{align}
        U_t(\epsilon,\phi) \leq \left[-2DK_{\mathrm{pw}} + \Vert \nabla^2\phi(\cdot) \Vert_\infty\right] U(\epsilon),
    \end{align}
    proving global exponential stability under the hypothesis.
\end{proof}
\begin{remark}
    If $\Omega$ is bounded and convex, the Payne--Weinberger inequality gives the explicit lower bound $K_{\mathrm{pw}} \geq \pi^2/\delta^2$, where $\delta$ is the diameter of $\Omega$. For the flat torus $\mathbb{T}^d$ we are considering in this section, $K_{\mathrm{pw}} = 1$.
\end{remark}
\begin{remark}
    Unconditional global exponential stability can be proved in relative entropy, that is using the Kullback--Leibler divergence as a Lyapunov functional; see Theorem \ref{th:convergence_in_KL} in the Appendix.
\end{remark}
\begin{remark}
    Equation \eqref{eq:ss_density} constitutes a mapping between the time invariant potential field $\phi$ and the resulting steady-state distribution (whose stability properties are assessed in Proposition \ref{th:stability_time_invariant}). Hence, we can write
    \begin{align}
        \bar{\rho}(x) = h(\phi)(x),
    \end{align}
    where $h$ is such a mapping.
\end{remark}

{
In this section, we are considering the case described in Remark~\ref{rem:parametrized}. Specifically, $v=\phi\in\mathcal{L}^2(\Omega)$ is a scalar potential and $\mathcal{G}(\phi)=-\nabla\phi$: the controller updates $\phi$, while the agents are driven by $u=-\nabla\phi$. For the steady-state map~\eqref{eq:ss_density}, a direct computation (accounting for the dependence of the normalization constant $A$ in \eqref{eq:A} on $\phi$) gives the sensitivity and its adjoint
    \begin{align*}
        h_\phi(\phi)[\delta] &= -\frac{h(\phi)}{D}\Big(\delta-\int_\Omega h(\phi)\,\delta\,\mathrm{d}x\Big),
        \\
        h_\phi(\phi)^*g &= -\frac{h(\phi)}{D}\Big(g-\int_\Omega h(\phi)\,g\,\mathrm{d}x\Big),
    \end{align*}
    so that the controller reads $\phi_t=\frac{\gamma}{D}\,h(\phi)\big(\ell_h(\rho)-\int_\Omega h(\phi)\,\ell_h(\rho)\,\mathrm{d}x\big)$.
}

Propositions \ref{th:ss_existence} and \ref{th:stability_time_invariant}, together with the steady-state expression \eqref{eq:ss_density}, prove existence and global exponential stability of the steady state for every potential satisfying \eqref{eq:cond_stab}.

In the next sections, we consider two representative scenarios with two different choices for the cost $\ell$.  

In these examples, the optimization variable is the potential $\phi$, while the physical velocity is $u=-\nabla\phi$. The Fokker--Planck dynamics are discretized on exactly periodic, cell-centered grids using an exponentially fitted Chang--Cooper finite-volume scheme \cite{chang1970practical}. We use 628 cells in 1D and $126\times126$ cells in 2D, corresponding to spatial steps $2\pi/628$ and $2\pi/126$, respectively. The time steps are $0.001$ in 1D and $0.01$ in 2D, and we consider a time horizon of $T=300$. The density update is subdivided when required by the positivity condition of the explicit scheme. Discrete probability mass is conserved without renormalizing the PDE solution.

\subsubsection{Aggregation}\label{sec:macro_agg}
\begin{figure*}[t]
    \centering
    \begin{subfigure}[t]{0.24\linewidth}
        \centering
        \includegraphics[width=\linewidth]{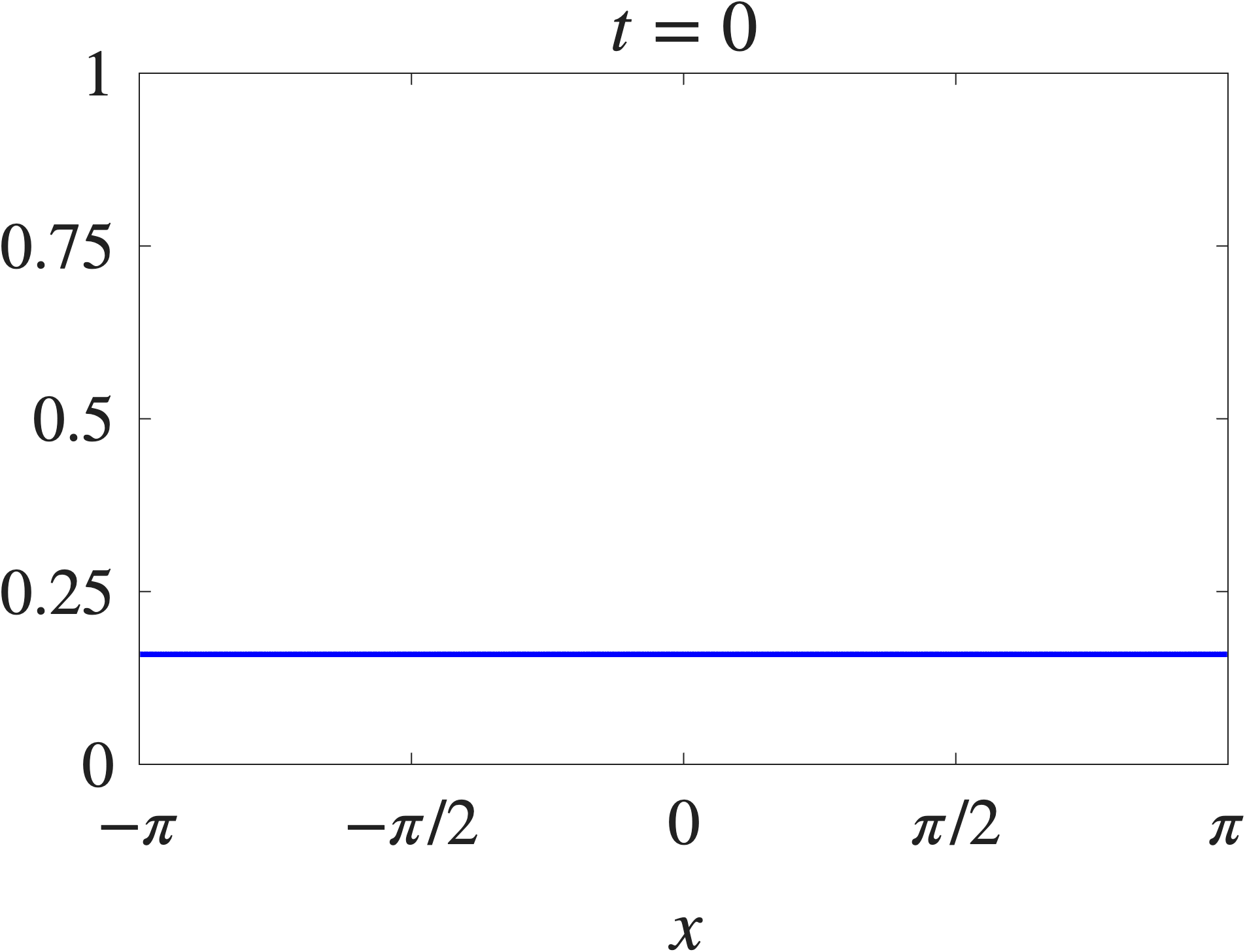}
        \caption{}
        \label{fig:panel_aa}
    \end{subfigure}
    \begin{subfigure}[t]{0.24\linewidth}
        \centering
        \includegraphics[width=\linewidth]{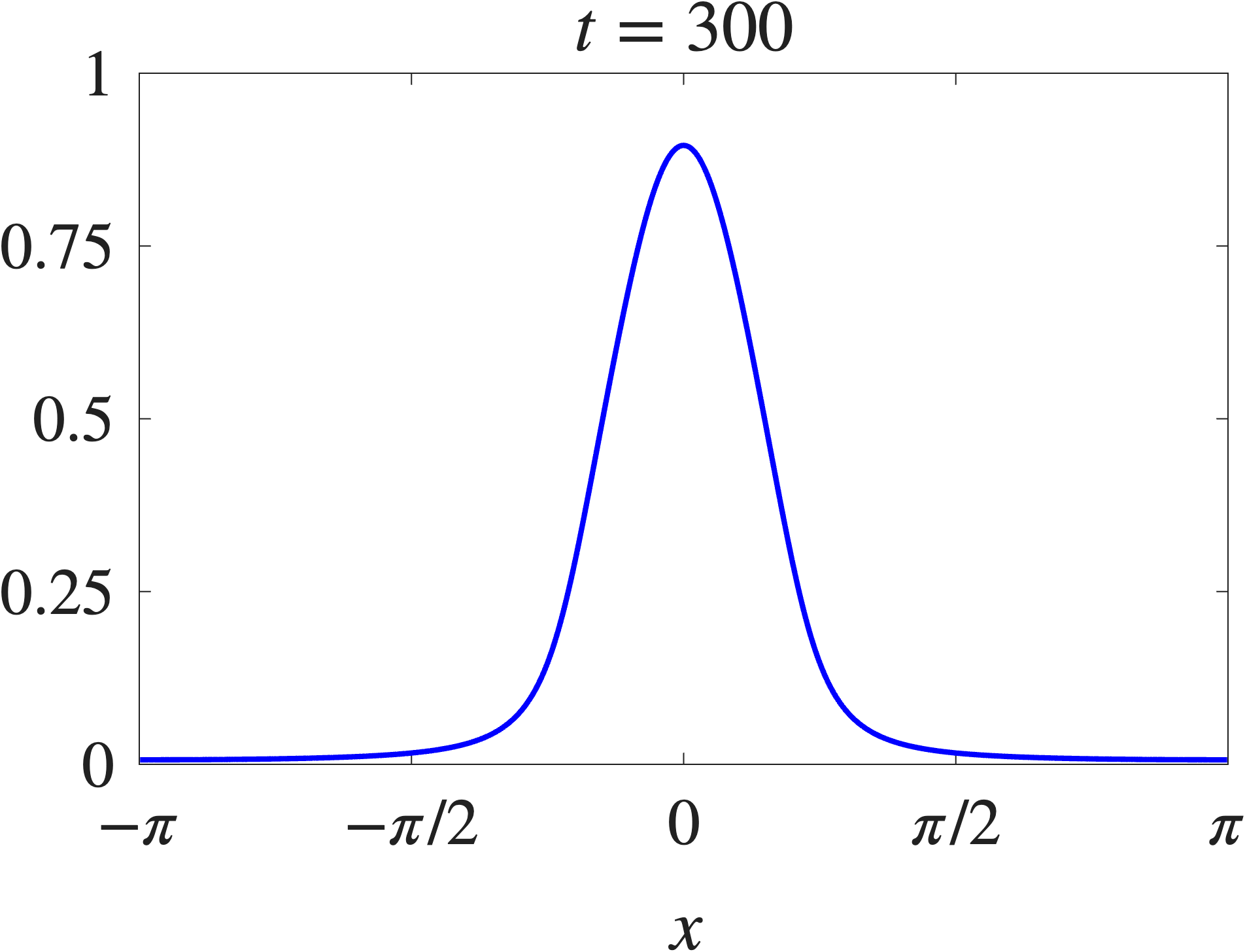}
        \caption{}
        \label{fig:panel_bb}
    \end{subfigure}
    \begin{subfigure}[t]{0.26\linewidth}
        \centering
        \includegraphics[width=\linewidth]{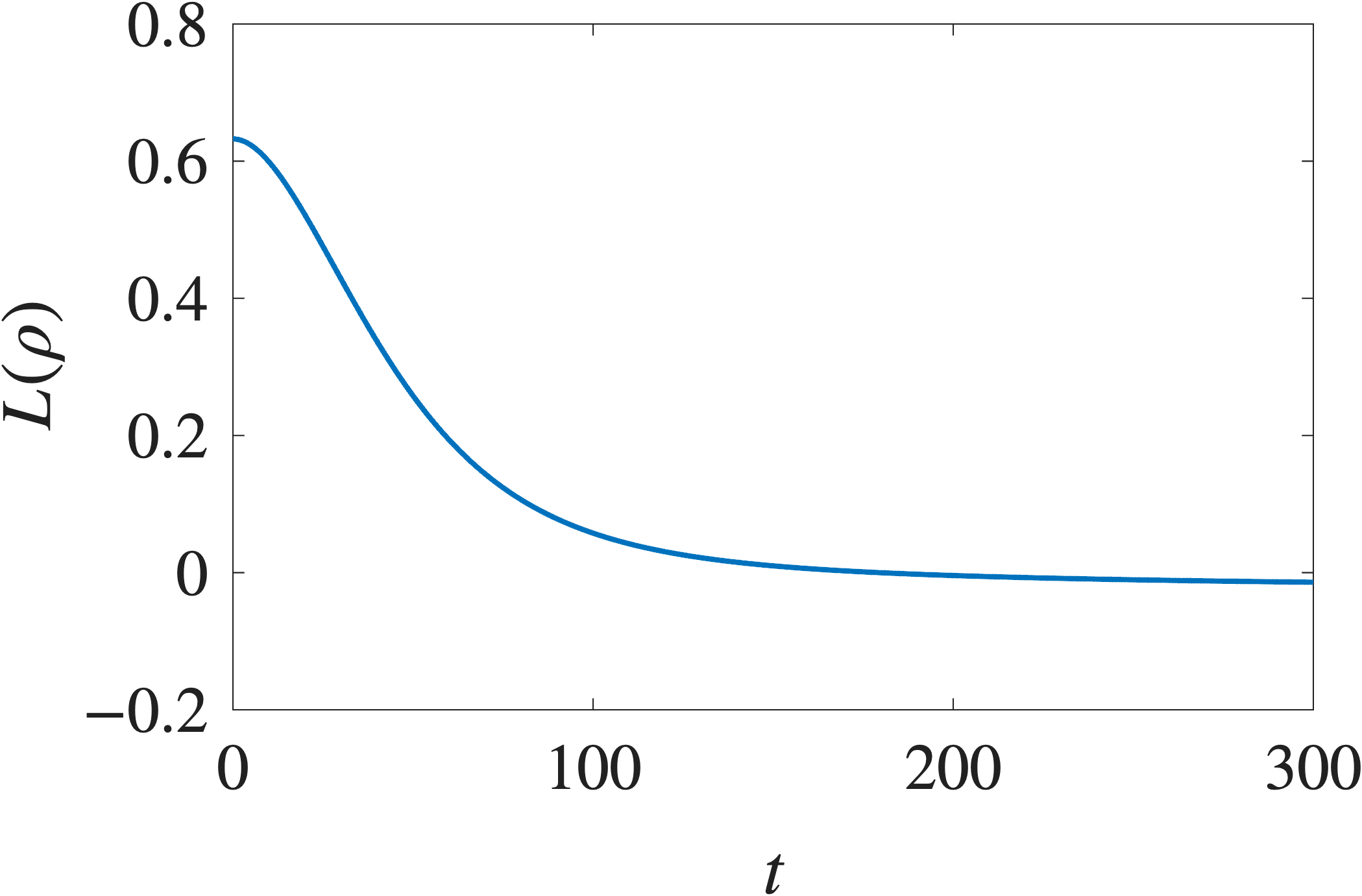}
        \caption{}
        \label{fig:panel_cc}
    \end{subfigure}
    \begin{subfigure}[t]{0.24\linewidth}
        \centering
        \includegraphics[width=\linewidth]{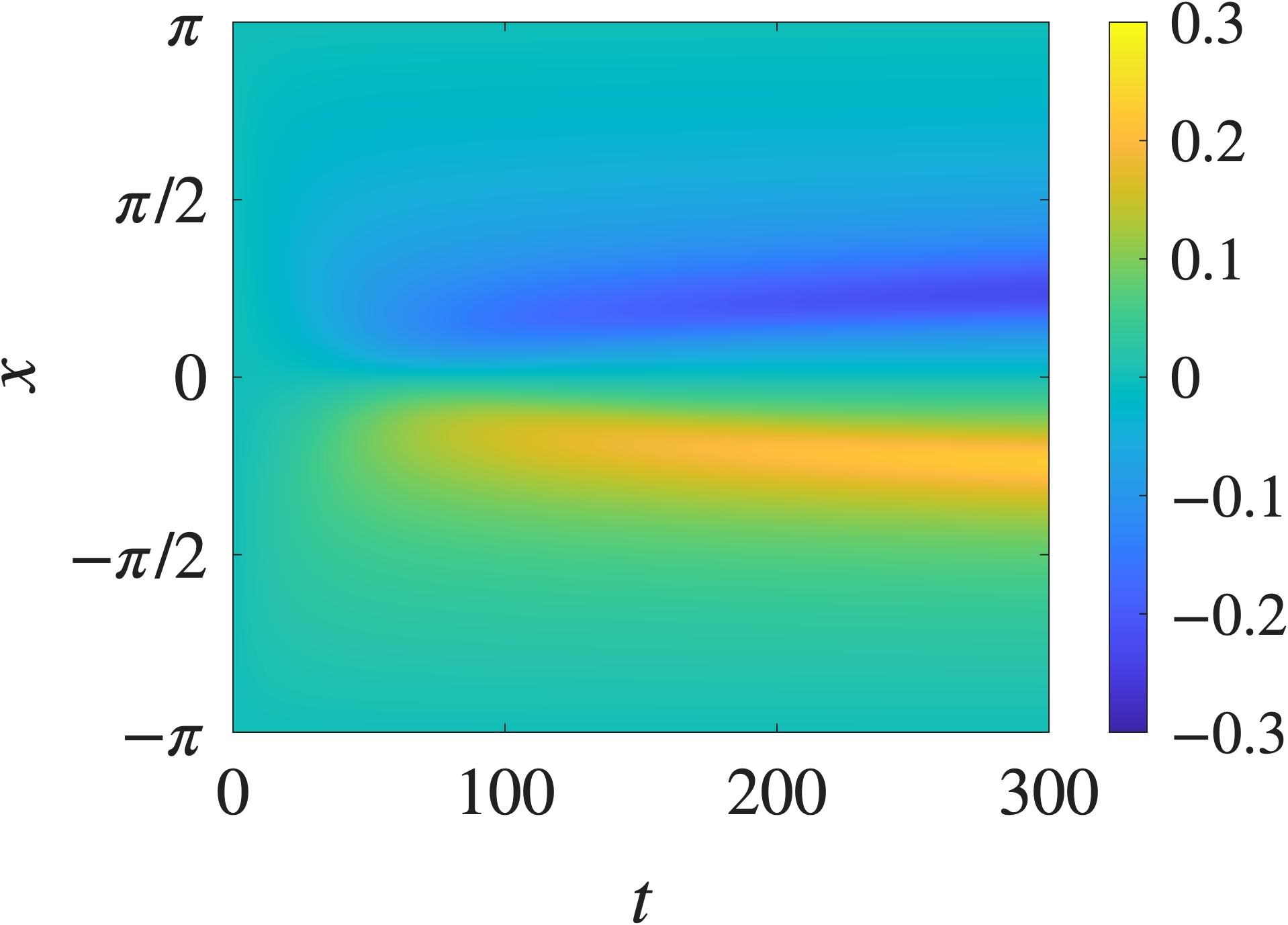}
        \caption{}
        \label{fig:panel_dd}
    \end{subfigure}
    
    \caption{Aggregation task. (a) Initial condition $\rho(x, 0)$ (b) Final density $\rho(x, T)$. (c) Time evolution of the cost in \eqref{eq:agg_cost} ($L(\rho) = \int_\Omega \ell(\rho)\,\mathrm{d}x$). (d) Spatio-temporal evolution of the control action $u(x, t)$. 
    }
    \label{fig:agg}
\end{figure*}
We consider $d=1$, that is $\Omega$ is the unit circle. We fix the cost as
\begin{align}\label{eq:agg_cost}
    \int_\Omega \ell(\rho(x, t))\,\mathrm{d}x = \mathrm{Var}(\rho(x, t)) - \lambda \,\mathrm{Ent}(\rho(x, t)),
\end{align}

The first term at the right-hand side measures the dispersion of the agents around $x=0$ (a circular analogue of the variance), that is
\begin{align}
    \mathrm{Var}(\rho(x,t)) = \int_\Omega (1-\cos(x))\rho(x, t)\,\mathrm{d}x.
\end{align}
The second one is the entropy, weighted by the coefficient $\lambda>0$, that is
\begin{align}
    \mathrm{Ent}(\rho(x, t)) = -\int_\Omega\rho(x, t)\log(\rho(x, t)) \mathrm{d}x.
\end{align}

Such a choice drives the swarm into a compact formation, minimizing its variance in $\Omega$. Simultaneously, the entropy term prevents the agents from collapsing onto a single point. 
The initial density is $\rho(x, 0) = 1/(2\pi)$ and we fix $D = 0.05$. We choose $\lambda = 0.2$ and $\gamma = 5\cdot10^{-4}$. Results in this scenario are reported in Fig.~\ref{fig:agg}, in terms of initial and final densities, time evolution of the cost, and spatio-temporal evolution of $u$. We observe that the cost \eqref{eq:agg_cost} settles to a negative value, which is due to the entropic term.

\subsubsection{Density regulation}\label{sec:density_reg_macro}
\begin{figure*}[t]
    \centering
    \begin{subfigure}[t]{0.3\linewidth}
        \centering
        \includegraphics[width=\linewidth]{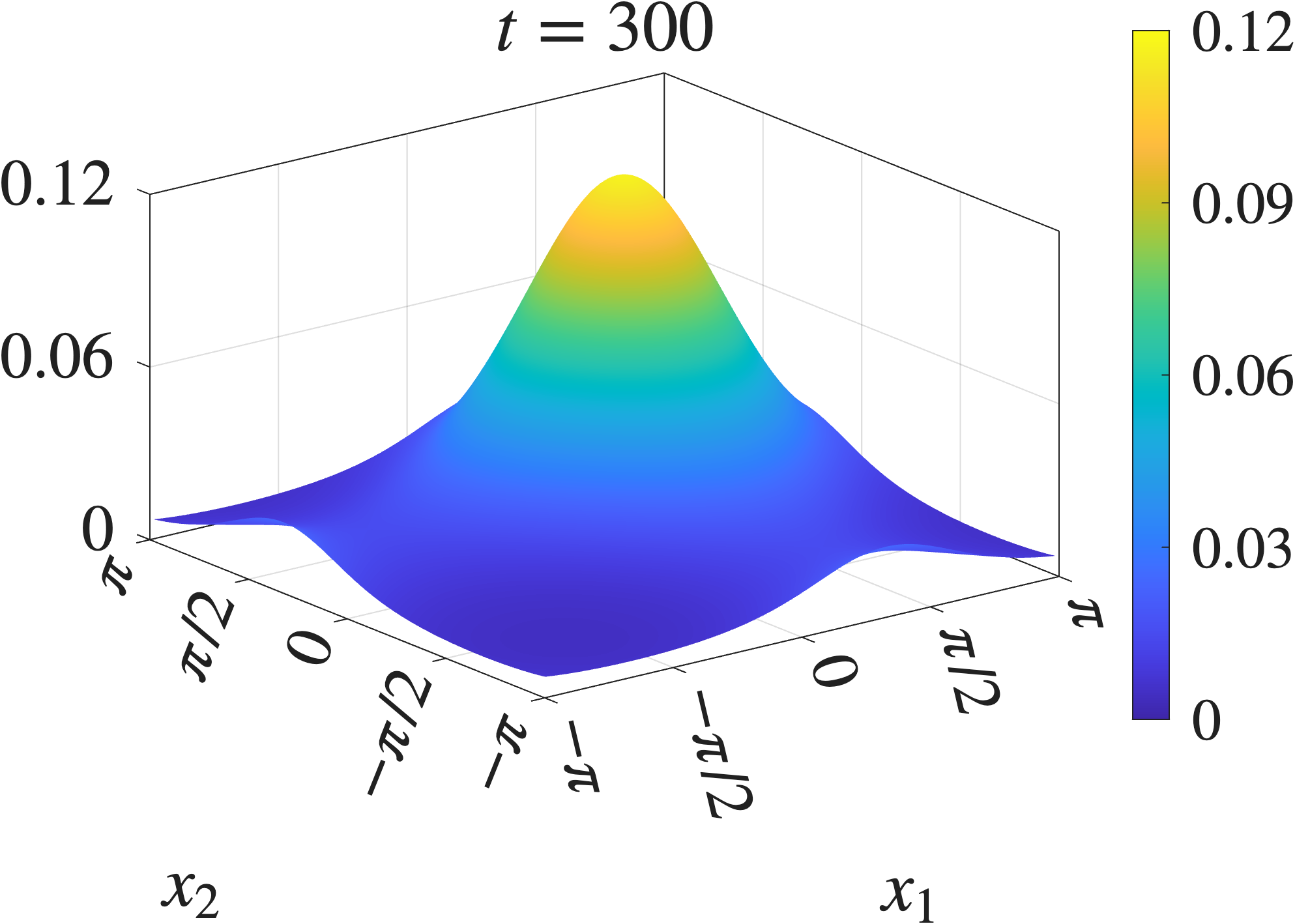}
        \caption{}
        \label{fig:panel_a}
    \end{subfigure}
    \hfill
    \begin{subfigure}[t]{0.3\linewidth}
        \centering
        \includegraphics[width=\linewidth]{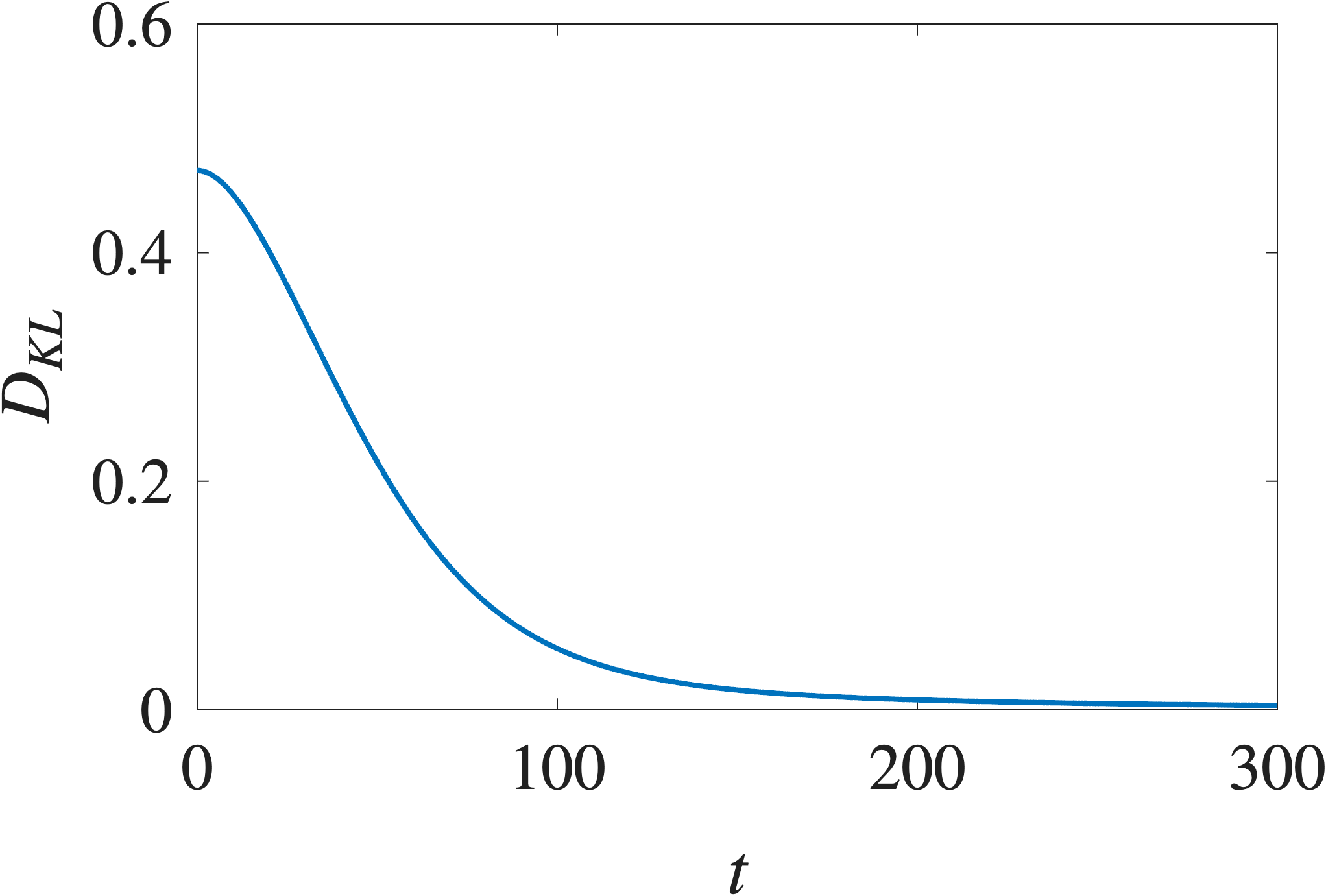}
        \caption{}
        \label{fig:panel_b}
    \end{subfigure}
    \hfill
    \begin{subfigure}[t]{0.3\linewidth}
        \centering
        \includegraphics[width=\linewidth]{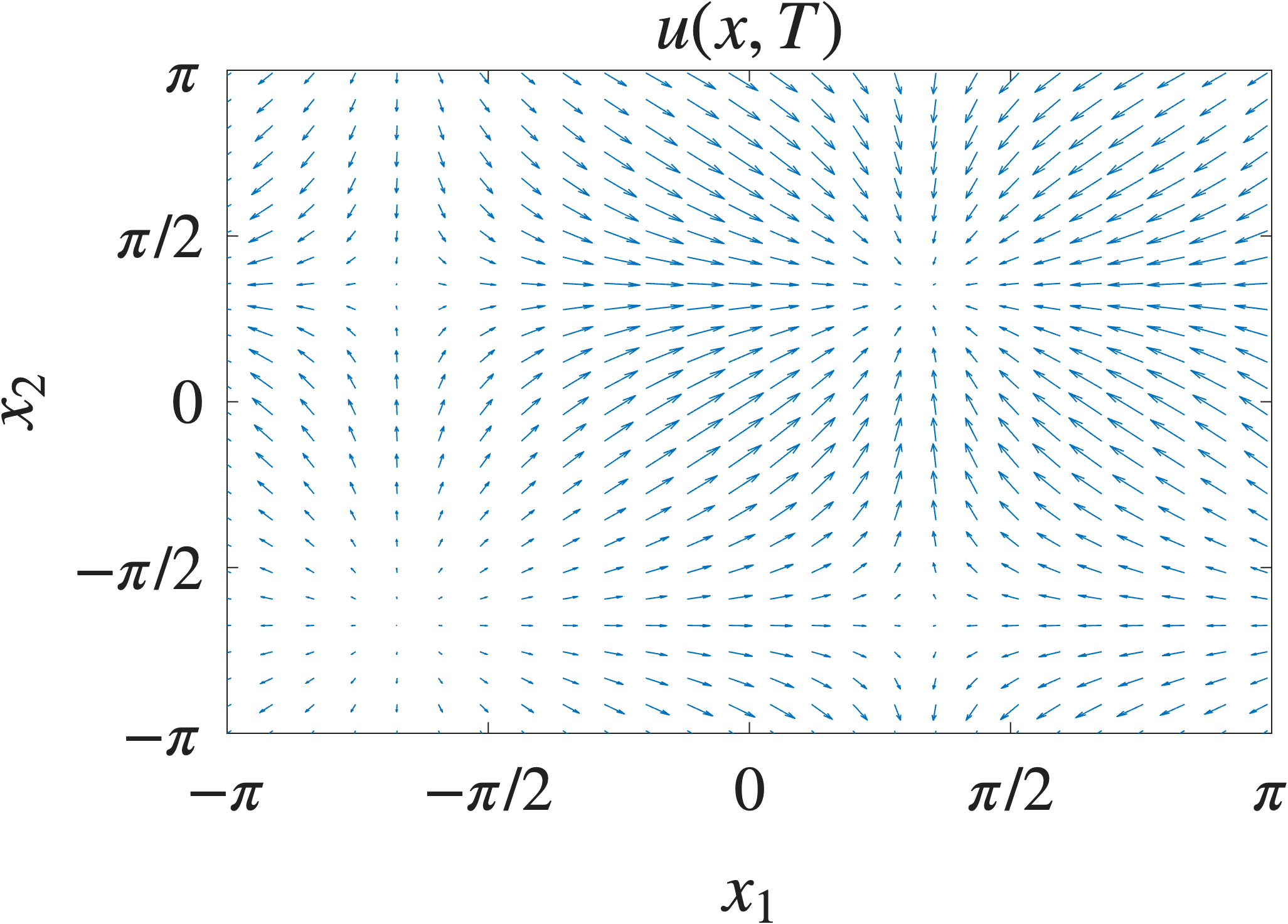}
        \caption{}
        \label{fig:panel_c}
    \end{subfigure}
    
    \caption{Density regulation task. (a) Final density: $\rho(x, T)$. (b) Time evolution of the KL divergence. (c) Control action $u(x, T)$. 
    }
    \label{fig:regulation}
\end{figure*}

As a further test showcasing the versatility of our strategy, we consider a density control problem and, hence, we choose
\begin{align}\label{eq:dkl}
    \int_\Omega\ell(\rho(x, t))\,\mathrm{d}x = D_{KL}(\rho(x, t), \rho^\mathrm{d}(x)),
\end{align}
where $\rho^\mathrm{d}$ is some time-invariant desired density profile, and $D_{KL}$ is the Kullback--Leibler divergence. Both this cost and the one in \eqref{eq:agg_cost} are bounded from below, as required by Assumption~\ref{ass:cost}: the dispersion term and the Kullback--Leibler divergence are nonnegative, and $\int_\Omega\rho\log\rho\,\mathrm{d}x\geq-\log|\Omega|$ by Jensen's inequality.

We consider $d=2$, making $\Omega$ the periodic square and $x = [x_1, x_2]$. We update $\phi$ with the controller of Remark~\ref{rem:parametrized}, set $u=-\nabla\phi$ in \eqref{eq:ls_single_integrators}, and integrate the resulting coupled dynamics ($\gamma = 10^{-3}$). 
We consider as desired density the following von Mises distribution:
\begin{align}\label{eq:vonmises}
    \rho^\mathrm{d}(x) = Z \left[\mathrm{exp}(\cos(x_1-\pi/3) + \cos(x_2 - \pi/3))\right],
\end{align}
where $Z$ is chosen to let $\rho^\mathrm{d}$ integrate to 1.  The initial density is $\rho(x, 0) = 1/(2\pi)^2$ and we fix $D = 0.05$. We obtain the results shown in Fig.~\ref{fig:regulation}, in which we show the density at $t=T$, the time evolution of the cost, and the control action at steady-state $u(x, T)$.

\begin{remark}[Local validity]\label{rem:local}
    Assumption~\ref{ass:ges_steady_states} holds with $K=2DK_{\mathrm{pw}}-M$ on $\mathcal{A}_M:=\{\phi:\Vert\nabla^2\phi\Vert_\infty\leq M\}$, $M<2DK_{\mathrm{pw}}$, and $L_h$, $L_\ell$, $L_J$ are finite only for bounded potentials and densities bounded away from zero. Hence, Theorem~\ref{th:main} applies to the two examples above only while the closed-loop system remains in such sets. Their optimal potentials do not ($\Vert\nabla^2\phi^\star\Vert_\infty$ equals $D/\lambda=0.25>2D$ for aggregation and $2D$ for density regulation), yet convergence is observed: the $\mathcal{L}^2$ certificate is conservative, and stability in fact holds unconditionally in relative entropy (Theorem~\ref{th:convergence_in_KL} in the Appendix).
\end{remark}

\section{Robustness Properties}
\label{sec:robustness}

In this section, we discuss the robustness properties of the closed-loop system~\eqref{eq:interconnected_system} to unknown perturbations in the macrodynamics~\eqref{eq:macro_dyn}.
To this end, we introduce $\Dyn: \mathcal{L}^2(\Omega) \times \mathcal{L}^2(\Omega;\R^m) \to \mathcal{L}^2(\Omega)$ defined as
\begin{align}
    \Dyn(\rho,u) := -\nabla\cdot\left[\rho f(x,u)\right] + D\nabla^2\rho,
\end{align}
which allows us to compactly rewrite the macrodynamics~\eqref{eq:macro_dyn} as 
\begin{align}\label{eq:nominal_macro_dyn}
    \rho_t(x, t) = \Dyn(\rho(x, t), u(x, t)).
\end{align}
Then, we consider a \emph{perturbed version} of the nominal dynamics~\eqref{eq:macro_dyn} described as 
\begin{align}\label{eq:perturbed_version}
    \rho_t(x, t) = \Dynd(\rho(x, t), u(x, t),d(x)),
\end{align}
where $d: \Omega \to \R^p$ ($p\in\{1,\dots,P\}$) models the perturbation, while $\tilde{\Dyn}: \mathcal{L}^2(\Omega) \times \mathcal{L}^2(\Omega;\R^m) \times {\mathcal{L}^2(\Omega;\mathbb{R}^p)} \to \mathcal{L}^2(\Omega)$ is such that 
\begin{align}\label{eq:pert_vs_unpert}
    \tilde{\Dyn}(\rho, u, 0) = \Dyn(\rho, u),
\end{align}
for all $\rho \in \mathcal{L}^2(\Omega)$ and $u\in\mathcal{L}^2(\Omega;\R^m)$.
In general, the steady-state density of the perturbed dynamics~\eqref{eq:perturbed_version} is different from the one of the nominal dynamics~\eqref{eq:nominal_macro_dyn} (i.e., the density $h(u)$, see Assumption~\ref{ass:steady_state_density}).
Accordingly, in the next assumption, we introduce a perturbed steady-state density for~\eqref{eq:perturbed_version}. 
\begin{assumption}\label{ass:perturbed_steady_state}
    There exists a probability density $\tilde{h}: \mathcal{L}^2(\Omega;\R^m) \to \mathcal{L}^2(\Omega)$ such that, for every time-invariant velocity field $\bar{u} \in \mathcal{L}^2(\Omega;\R^m)$, it holds
    \begin{align}\label{eq:stazionarity_perturbed}
        \Dynd(\tilde{h}(\bar{u})(x), \bar{u}(x), d(x)) = 0,
    \end{align}
    for all $x \in \Omega$.
    Furthermore, there exists $L_{\tilde{h}}>0$ such that 
    \begin{align}
        \norm{\tilde{h}_u(u)} \leq L_{\tilde{h}},\label{eq:lipschitz_tilde_h}
    \end{align} 
    for all $u \in \mathcal{L}^2(\Omega;\R^m)$.
\end{assumption}

Also in this perturbed scenario, we assume exponential stability properties for the equilibria identified by $\tilde{h}$.
To this end, as before, we consider a time-invariant velocity field $\bar{u} \in \mathcal{L}^2(\Omega;\R^m)$ and introduce the boundary-layer system associated to~\eqref{eq:perturbed_version}, namely 
\begin{align}\label{eq:BL_system_perturbed}
    \tilde{\epsilon}_t(x, t) = -\Dynd(\tilde{h}(\bar{u})(x) - \tilde{\epsilon}(x, t) , \bar{u}(x), d(x)),
\end{align}
where we use the perturbed error coordinate $\tilde{\epsilon}(x, t) := \tilde{h}(\bar{u})(x)-\rho(x, t)$.

Given the functional $U(\tilde{\epsilon}(\cdot,t)) = \frac{1}{2}\| \tilde{\epsilon}(\cdot, t)\|_2^2$, we accordingly denote the time derivative of $U$ along the trajectories of the boundary layer system~\eqref{eq:BL_system_perturbed} as
\begin{align}
    U_t(\tilde{\epsilon},\bar{u},d) \!= \!-\!\int_\Omega \!\tilde{\epsilon}(x,t)\left(\Dynd(\tilde{h}(\bar{u})(x) \! - \! \tilde{\epsilon}(x, t) , \bar{u}(x), d(x))\right) \mathrm{d}x.
\end{align}

\begin{assumption}[Global exponential stability in $\mathcal{L}^2(\Omega)$]\label{ass:ges_steady_states_perturbed}
    System~\eqref{eq:BL_system_perturbed} satisfies
    \begin{align}\label{eq:stability_condition_perturbed}
       U_t(\tilde{\epsilon},\bar{u},d) \leq - K U(\tilde{\epsilon})
    \end{align}
    where $K>0$ represents the rate of convergence. As in Assumption~\ref{ass:ges_steady_states}, \eqref{eq:stability_condition_perturbed} must hold for any $\bar{u}$, $d$ and admissible initial condition. 
\end{assumption}
Since the steady-state density is now different, also problem~\eqref{eq:problem_distribution} must be appropriately modified.
Namely, we now consider
\begin{subequations}\label{eq:problem_distribution_perturbed}
    \begin{align}
        \min_{\rho, u} &\int_{\Omega} \ell(\rho(x))\,\mathrm{d}x
        \\
        \subj \: & \:\rho(x) = \tilde{h}(u)(x),\quad \forall x \in \Omega.
    \end{align}    
\end{subequations}
We still use the controller~\eqref{eq:controller} designed for the nominal dynamics~\eqref{eq:nominal_macro_dyn} or, equivalently, for problem~\eqref{eq:problem_distribution}, namely, the controller employing the ``nominal'' sensitivity function $h_u$.
Hence, in this perturbed scenario, the resulting closed-loop system is described by
\begin{subequations}\label{eq:perturbed_closed_loop}
    \begin{align}
        \rho_t(x, t) &=\Dynd(\rho(x, t), u(x, t), d(x))
        \\
        u_t(x, t) &= -\gamma[\ell_h (\rho)h_u(u)(x, t)]\T.
    \end{align}
\end{subequations}
As we show next, a sufficient condition for preserving the convergence properties of the perturbed closed-loop system~\eqref{eq:perturbed_closed_loop} is that the disturbance \(d(x)\) leaves the sensitivity \(h_u\) unchanged, even if it modifies the steady-state density \(h\). To formalize this condition, we define \(\ellt(u) := \ell(\tilde{h}(u))\) and introduce the following assumption.
\begin{assumption}
    \label{ass:cost_perturbed}
    The perturbed reduced cost $\tilde{J}(u):=\int_\Omega\ellt(u)\,\mathrm{d}x$ is bounded from below,  its gradient $\tilde \ell_u$ is Lipschitz continuous,     and $\ell_h$ is $L_\ell$-Lipschitz     for some $L_\ell > 0$. Moreover, it holds 
    \begin{align}\label{eq:sensitivy_does_not_change}
        \tilde{h}_u(\bar{u}) = h_u(\bar{u}),
    \end{align}
    for all $\bar{u} \in \cL^2(\Omega;\R^m)$.
\end{assumption}

With Assumption~\ref{ass:cost_perturbed} at hand, we are ready to state the convergence properties of the perturbed closed-loop system~\eqref{eq:perturbed_closed_loop}.
\begin{theorem}\label{th:robustness}
    Let Assumptions~\ref{ass:perturbed_steady_state},~\ref{ass:ges_steady_states_perturbed}, and~\ref{ass:cost_perturbed} hold. {Assume system~\eqref{eq:perturbed_closed_loop} admits a global admissible and sufficiently regular solution.}
    Moreover, assume that there exists $L_h > 0$ such that $\norm{h_u(u)} \leq L_{h}$ for all $u \in \cL^2(\Omega;\R^m)$.
    Define
    
    \begin{align}\label{eq:bar_gamma_robust}
        \bar{\gamma}:= \frac{K}{\big(2 L_{\tilde{h}}L_hL_\ell+\frac{1}{2}(L_{\tilde h}+L_hL_\ell)^2\big)}.
    \end{align}
    
    Then, for all $\gamma \in (0,\bar{\gamma})$, the trajectories of system~\eqref{eq:perturbed_closed_loop} satisfy 
    \begin{align}
        \lim_{t\to\infty} \| \tilde{h}(u)(\cdot, t)-\rho(\cdot, t)\|_2 = 0, \quad \lim_{t\to\infty} \| \ellt_u(u(\cdot, t))\|_2 = 0,
    \end{align}
    for all initial probability densities $\rho(\cdot,0)\in\mathcal{L}^2(\Omega)$ and all $u(\cdot,0)\in\mathcal{L}^2(\Omega;\R^m)$.
\end{theorem}
\begin{proof}
    The proof follows the same approach of the proof of Theorem~\ref{th:main}.
    Then, first of all, we rewrite~\eqref{eq:perturbed_closed_loop} by using the error coordinate $\tilde{\epsilon}(x,t)$ used in~\eqref{eq:BL_system_perturbed}, thus obtaining
    \begin{subequations}\label{eq:perturbed_closed_loop_error}
        \begin{align}
            \tilde{\epsilon}_t(x, t) & = -\Dynd(\tilde{h}(u)(x)-\tilde{\epsilon}(x, t) , u(x, t), d(x)) \nonumber\\&\quad + \tilde{h}_t(u(x,t))
            \label{eq:perturbed_closed_loop_error_density}
            \\
            u_t(x, t) &= -\gamma[\ell_h (\rho)h_u(u)(x, t)]\T.\label{eq:perturbed_ut_error}
        \end{align}
    \end{subequations}
    Then, we consider the composite Lyapunov functional $V(\tilde{\epsilon}(\cdot,t),u(\cdot,t)) := U(\tilde{\epsilon}(\cdot,t)) + W(u(\cdot,t))$, where $U$ has been defined above Assumption~\ref{ass:ges_steady_states_perturbed} and
    \begin{align*}
        W(u(\cdot,t)) &:= \int_\Omega \ellt(u(x, t))\,\mathrm{d}x.
    \end{align*}
    Since the sensitivity function $\tilde{h}_u$ coincides with the nominal sensitivity $h_u$ used in the controller~\eqref{eq:perturbed_ut_error} (see Assumption~\ref{ass:cost_perturbed}), the remainder of the proof follows the same steps of the proof of Theorem~\ref{th:main}, yielding the expression for $\bar{\gamma}$ given in~\eqref{eq:bar_gamma_robust}. Note that, in light of~\eqref{eq:sensitivy_does_not_change}, one can take $L_{\tilde{h}} = L_h$, in which case \eqref{eq:bar_gamma_robust} coincides with~\eqref{eq:bar_gamma}.
\end{proof}
Note that Remark~\ref{rem:parametrized} for parametrized control inputs holds also for the perturbed scenario considered here.

\begin{remark}\label{rem:robustness}
    Theorem~\ref{th:robustness} admits two natural extensions. First, one could consider time-varying disturbances $d(x,t)$, provided that they admit a common stationary density $\tilde{h}(\bar{u})$ for all $t \in \R$ and each constant input $\bar{u}$. In the finite-dimensional setting, the packet losses between the plant and the controller considered in~\cite{carnevale2025almost} provide an example of disturbances with this property. Second, condition~\eqref{eq:sensitivy_does_not_change} can be relaxed by requiring the existence of $\alpha > 0$ { and $c>0$} such that
    \begin{subequations}
    \begin{align}
        \big\langle (v\tilde{h}_u(\bar{u}))\T, (vh_u(\bar{u}))\T\big\rangle \geq \alpha \big\Vert (v\tilde{h}_u(\bar{u}))\T\big\Vert_2^2,\\
        { \|(vh_u(\bar{u}))\T\|_2 \leq c \| (v\tilde{h}_u(\bar{u}))\T \|_2,}
    \end{align}
    \end{subequations}
    for all $v \in \mathcal{L}^2(\Omega)$ and all $\bar{u} \in \cL^2(\Omega;\R^m)$. Since these extensions lie beyond the scope of this paper, we retain the stronger but simpler condition stated in Assumption~\ref{ass:cost_perturbed} to streamline the analysis.
\end{remark}

\begin{example}
    Let us consider the drift function
    \begin{align}\label{eq:drift}
        f(x,u) = D \nabla \log(h(u)).
    \end{align}
    Then, the stationary Fokker--Planck equation becomes 
    \begin{align}
        0 = -\nabla \cdot [D \nabla \log(h(u))\rho] + D\nabla^2 \rho,
    \end{align}
    which is solved by $\rho = h(u)$.
    Now, let us consider a perturbed version of the drift function in~\eqref{eq:drift}, namely 
    \begin{align}\label{eq:perturbed:drift}
        \tilde{f}(x,u) = D \nabla \log(h(u) + d),
    \end{align}
    where $d$ does not depend on $u$.
    Then, the stationary Fokker--Planck equation becomes 
    \begin{align}
        0 = -\nabla \cdot [D \nabla \log(h(u) + d)\tilde{\rho}] + D\nabla^2 \tilde{\rho},
    \end{align}
    which is solved by $\tilde{\rho} = \tilde{h}(u) := h(u) + d$ (provided that $h(u)+d>0$ in $\Omega$ and $\int_\Omega d\,\mathrm{d}x = 0$, so that $\tilde{\rho}$ is a probability density).
    Hence, we obtained a different steady state function but the same ``sensitivity function'', namely, it holds
    \begin{align}
        \tilde{h}_u(u) = h_u(u). 
    \end{align}
\end{example}

\subsection{Numerical validation in perturbed scenarios}
\begin{figure}[t]
    \centering
    \begin{subfigure}[t]{0.53\linewidth}
        \centering
        \includegraphics[width=\linewidth]{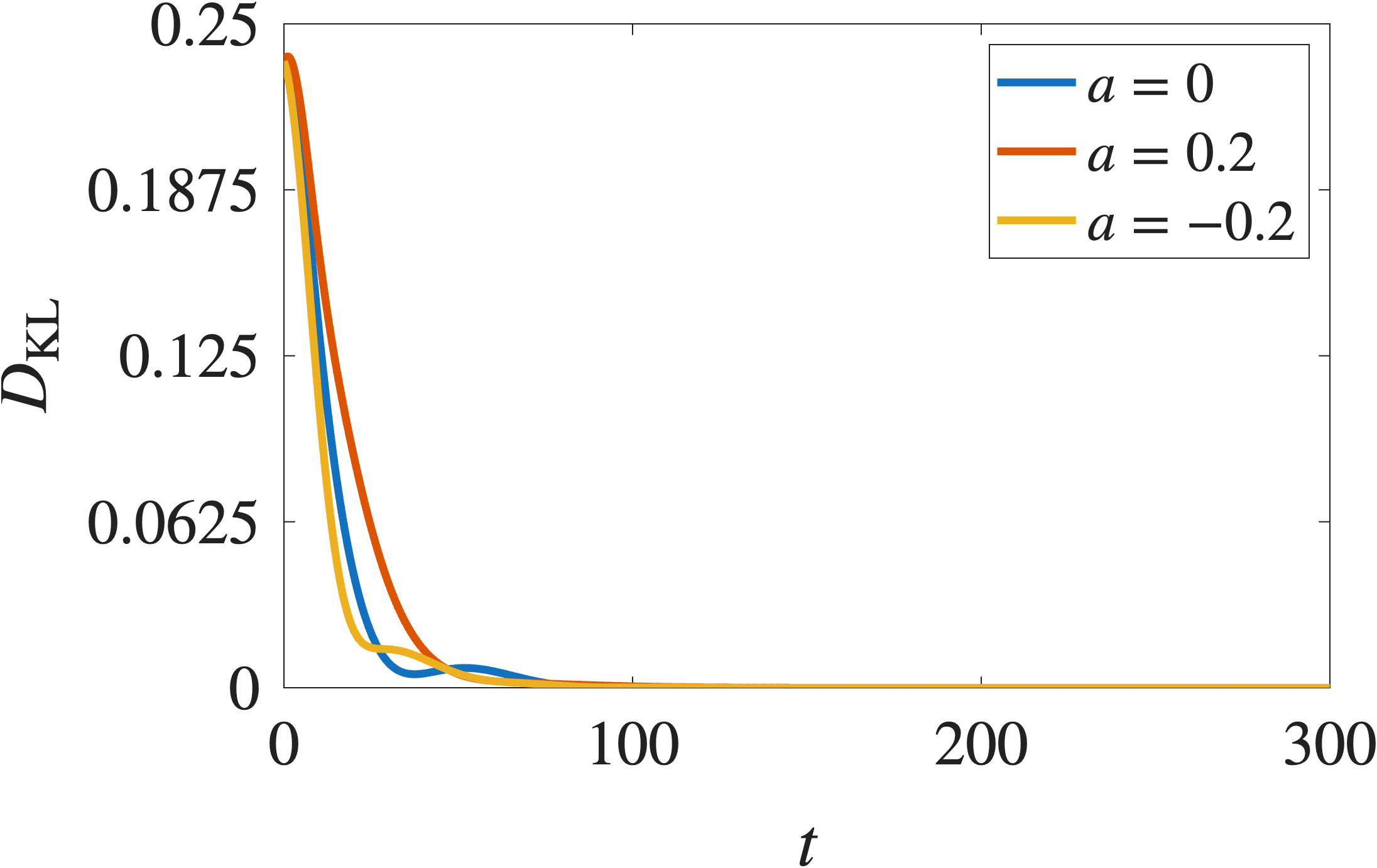}
        \caption{}
        \label{fig:robustness_cost}
    \end{subfigure}\hfill    \begin{subfigure}[t]{0.47\linewidth}
        \centering
        \includegraphics[width=\linewidth]{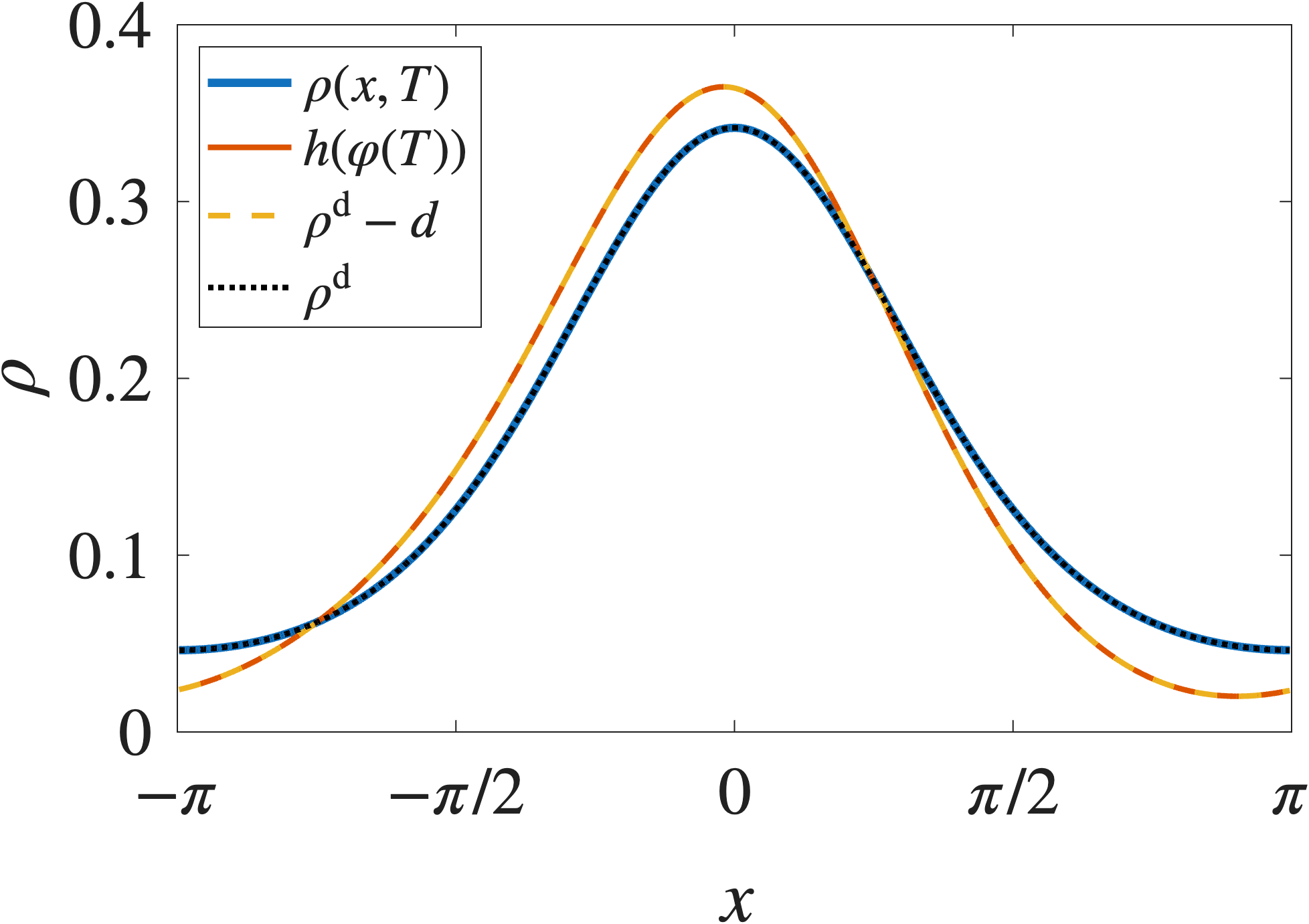}
        \caption{}
        \label{fig:robustness_density}
    \end{subfigure}
    \caption{Robustness to perturbations not affecting the sensitivity: (a) time evolution of the cost; (b) steady-state density displacement.}
    \label{fig:robustness_nominal}
\end{figure}
In this section, we provide a numerical validation of our robustness results. We first investigate a sensitivity-preserving perturbation of the type considered in Theorem~\ref{th:robustness}, verifying the admissibility of the perturbed stationary density along the numerical trajectories.
Then, for the sake of completeness, we also investigate a scenario beyond the sufficient conditions of Theorem~\ref{th:robustness} (see Remark~\ref{rem:robustness}) to assess the numerical robustness of the proposed controller.
\subsubsection{Different equilibrium map, same sensitivity}
We illustrate the perturbation mechanism of Example~1 through a density regulation task on the periodic domain $\Omega=[-\pi,\pi]$. We set $D=0.05$ and consider the nominal equilibrium map in \eqref{eq:ss_density}. The objective is to minimize $D_{\mathrm{KL}}(\rho,\rho^\mathrm{d})$, where $\rho^\mathrm{d}(x)$ is a 1D von Mises distribution with zero mean and unitary concentration coefficient; see \eqref{eq:vonmises} for its 2D generalization. The perturbed plant drift is \eqref{eq:perturbed:drift} with
\begin{align}
    d(x)&=\frac{a}{2\pi}\sin(x-\pi/4),
\end{align}
and we compare the nominal case $a=0$ with $a=\pm0.2$. The disturbance is time invariant, with null integral over the domain, and is independent of $\phi$. This zero-mean spatial perturbation preserves the normalization of the stationary density and leaves its sensitivity with respect to the control unchanged. Nevertheless, it introduces a nontrivial mismatch in the stationary density, which the controller compensates through the feedback optimization dynamics.

We initialize the density uniformly and set $\phi(x,0)=0$, using the same controller gain $\gamma=0.002$ in all scenarios. The Fokker--Planck equation is discretized on a periodic mesh of $314$ cells using a conservative Chang--Cooper scheme. We use a time step $\Delta t=0.005$, with positivity-preserving substeps for the plant, and integrate up to $T=1000$. Positivity of $h(\phi)+d$ and of the evolving density is verified throughout each trial. Halving the time step and doubling the spatial resolution in the $a=0.2$ case yield density differences below $6.3\times10^{-6}$ in the discrete $\mathcal{L}^2$ norm at $t=50$.

Fig.~\ref{fig:robustness_cost} shows the cost over the first $300$ time units. Although the perturbation modifies the transient response, all three cases approach the target, with final KL divergence below $10^{-11}$. Fig.~\ref{fig:robustness_density} illustrates the compensation mechanism for $a=0.2$: the physical density approaches $\rho^\mathrm{d}$, whereas the nominal equilibrium map approaches $\rho^\mathrm{d}-d$. The latter is positive for the selected disturbance, making the target attainable by the perturbed plant. These results illustrate convergence with unchanged equilibrium sensitivity within the admissible region $h(\phi)+d>0$, whose positivity is checked along the simulated trajectories.

\subsubsection{Perturbed diffusion coefficient}
For further validating the robustness of our control solution, we consider a scenario that is not covered by Assumption \ref{ass:cost_perturbed} and, consequently, Theorem~\ref{th:robustness}. In particular, we show a perturbed version of the scenarios discussed in Secs.~\ref{sec:macro_agg} (aggregation in 1D) and~\ref{sec:density_reg_macro} (density regulation in 2D). 

\begin{figure*}[t]
    \centering
    \begin{subfigure}[t]{0.23\linewidth}
        \centering
        \includegraphics[width=\linewidth]{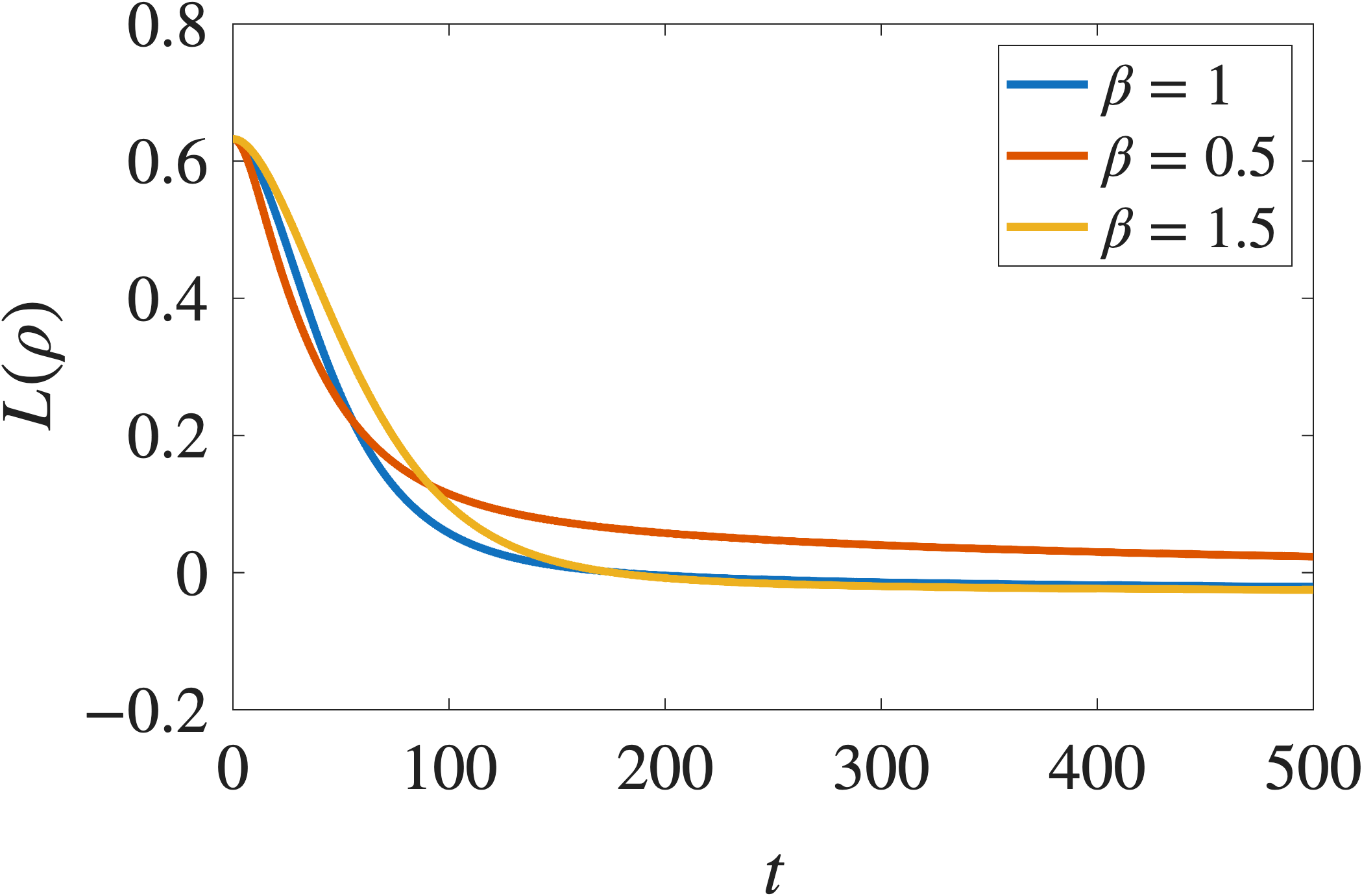}
        \caption{}
        \label{fig:panel_cost_robustness_1d}
    \end{subfigure}
    \begin{subfigure}[t]{0.23\linewidth}
        \centering
        \includegraphics[width=\linewidth]{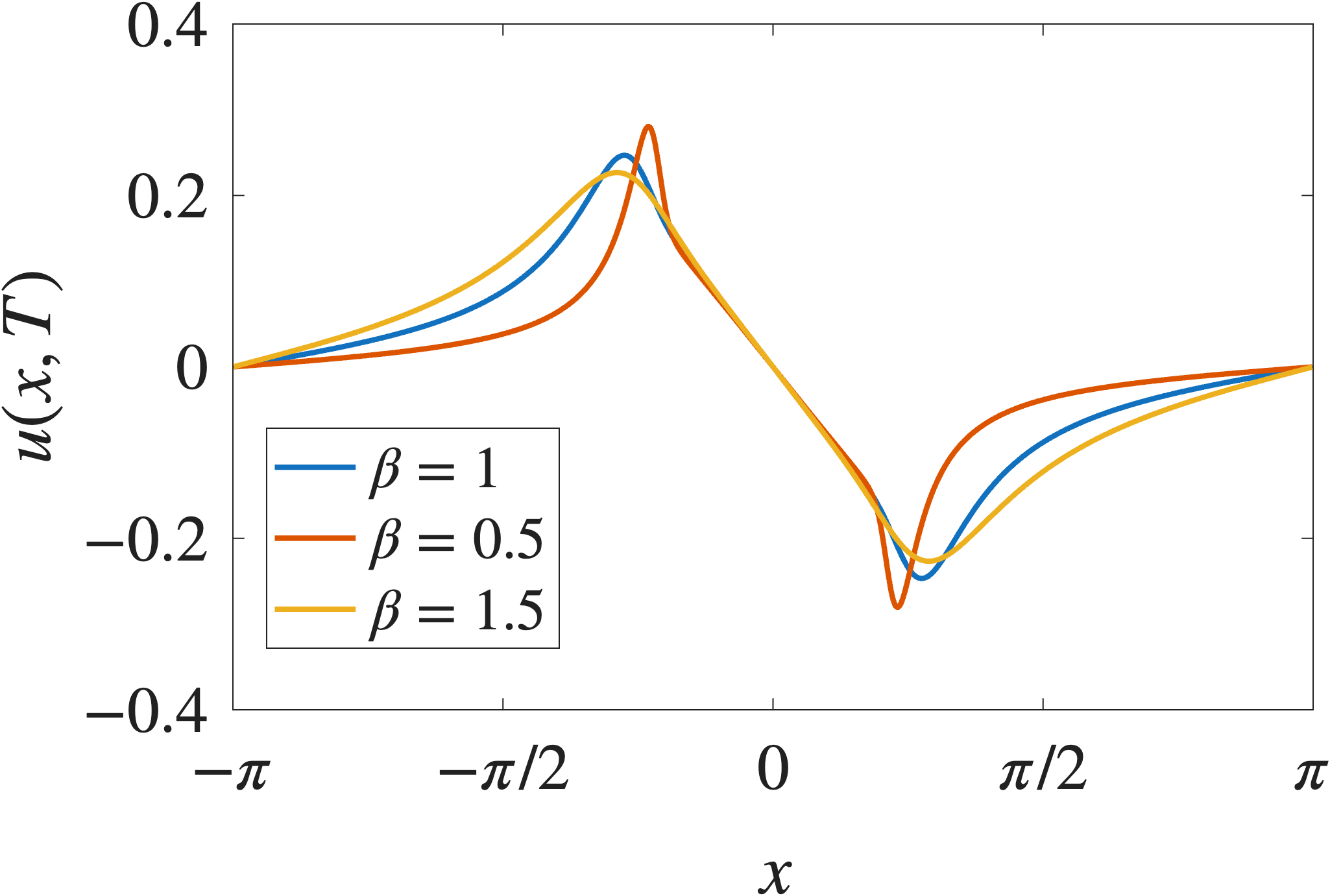}
        \caption{}
        \label{fig:panel_u_robustness_1D}
    \end{subfigure}
    \begin{subfigure}[t]{0.23\linewidth}
        \centering
        \includegraphics[width=\linewidth]{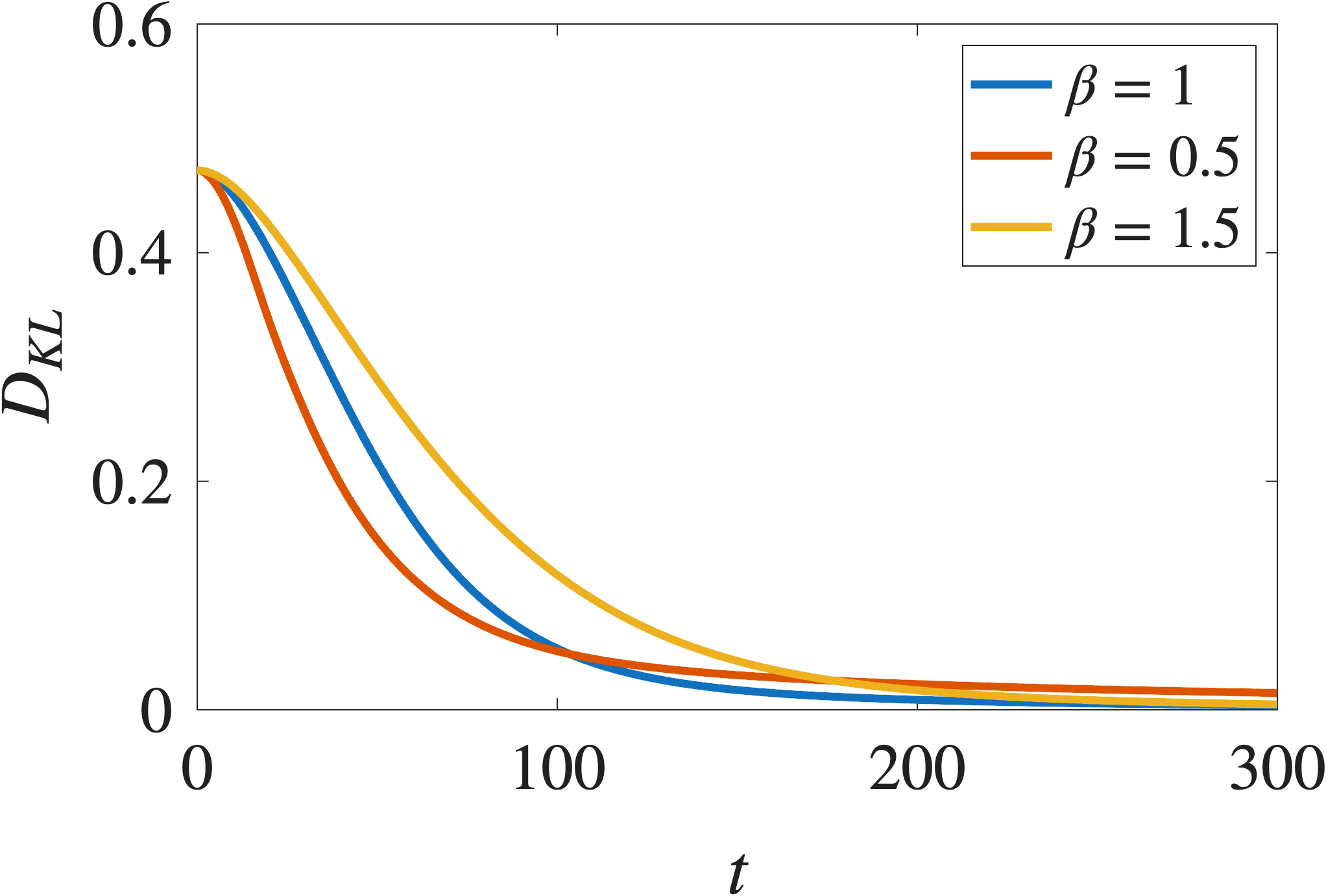}
        \caption{}
        \label{fig:panel_dkl_robustness_2D}
    \end{subfigure}
    \begin{subfigure}[t]{0.23\linewidth}
        \centering
        \includegraphics[width=\linewidth]{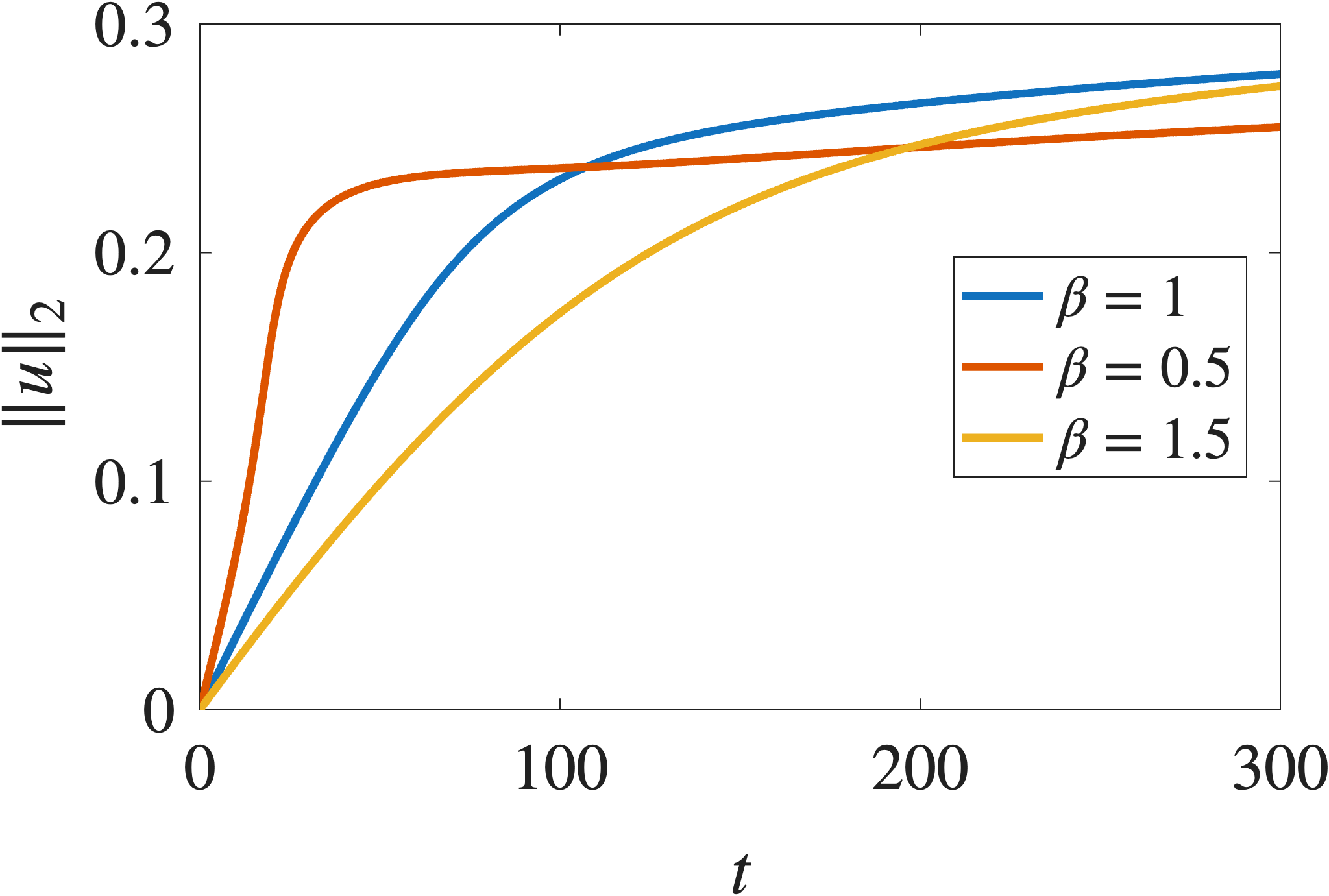}
        \caption{}
        \label{fig:panel_u_robustness_2D}
    \end{subfigure}
    \caption{Robustness to parametric uncertainty on the diffusion coefficient $D$ ($\beta = 1$ is the nominal case, $\beta = 0.5,1.5$ correspond to a parametric uncertainty of $\mp50\%$). 1D aggregation: (a) Time evolution of the cost $L(\rho) = \int_\Omega \ell(\rho)\,\mathrm{d}x$; (b) Control action at $t=500$. 2D density control: (c) Time evolution of $D_{KL}$; (d) Time evolution of $\Vert u\Vert_2$.}
    \label{fig:robustness}
\end{figure*}
We first analyze a 1D aggregation trial, using the same setting introduced in Sec.~\ref{sec:macro_agg}. The actual Fokker–Planck dynamics evolves with diffusion coefficient $D$, whereas the controller employs the sensitivity function $h_u$ corresponding to the nominal value $\hat D=\beta D$. 
We compare the nominal case (that is, $\beta=1$) with two scenarios over a time horizon $T=500$: $\beta = 0.5$ and $\beta = 1.5$ corresponding to a positive or negative parameter uncertainty of 50\%. Results in such a scenario are reported in Fig.~\ref{fig:robustness}. Specifically, observing the time evolution of the cost in Fig.~\ref{fig:panel_cost_robustness_1d}, we see that, despite the presence of parametric uncertainty, steady-state performance is comparable with the nominal case. Moreover, perturbed scenarios may converge faster or slower depending on the sign of the parametric uncertainty; for instance, when $\beta = 0.5$ the cost is still decreasing at the end of our simulation trial. In Fig.~\ref{fig:panel_u_robustness_1D}, we show the steady-state control $u(x, T)$.

In a similar vein, we perturbed the density regulation trial described in Sec.~\ref{sec:density_reg_macro}. Specifically, assuming the same setup, we forced the controller to only access the sensitivity function $h_u$ corresponding to $\hat{D} = \beta D$ for $\beta=0.5, 1.5$. In accordance with the 1D aggregation trial, in Fig.~\ref{fig:panel_dkl_robustness_2D}, we observe that the cost converges to the same value in both the nominal or perturbed cases. 
The diffusion mismatch alters the stationary density map and the sensitivity employed by the controller. As a result, both the feedback update and the transient relaxation of the density are affected, leading to different convergence rates (see for instance Fig.~\ref{fig:panel_u_robustness_2D}, where we show the time evolution of $\Vert u\Vert_2$). The numerical results indicate that the controller can retain satisfactory steady-state performance even when the sensitivity-preserving condition of Theorem~\ref{th:robustness} does not hold.

\section{Deployment on multi-agent systems}\label{sec:deployment}

In applications, {differently from the setting considered so far}, we deal with multi-agent systems of finite size. This calls for two conceptual bridges to adapt our strategy to realistic settings. In particular, a \emph{micro-to-macro} bridge links microscopic states with macroscopic observables of interest. Then, to convert our macroscopic control action $u(x, t)$ into microscopic actions for the agents $u_i(t)$, a \textit{macro-to-micro} bridge is needed. See \cite{di2026multi} for a more detailed description of such a multi-scale setup.

In this work, we estimate the distribution $\rho$ from the agents' positions $x_i$ with histograms and Gaussian smoothing (implementation details are provided in the next sections). To recast $u$ into a microscopic control action $u_i$, for the sake of simplicity, we proceed via spatial collocation, that is,
\begin{align}\label{eq:macro_micro_bridge}
    u_i(t) = u(x_i(t), t),
\end{align}
where $x_i$ is the state of the $i$-th agent.

\subsection{Example}
Here we propose the same numerical validation that we discussed in Sec.~\ref{sec:example_macro}, but considering a discrete set of agents, that is $N<+\infty$. Such an analysis allows us to quantify to which extent the continuum hypothesis underlying our approach can be used in realistic settings.

\subsubsection{Aggregation} 
\begin{figure*}[t]
    \centering
    \begin{subfigure}[t]{0.3\linewidth}
        \centering
        \includegraphics[width=\linewidth]{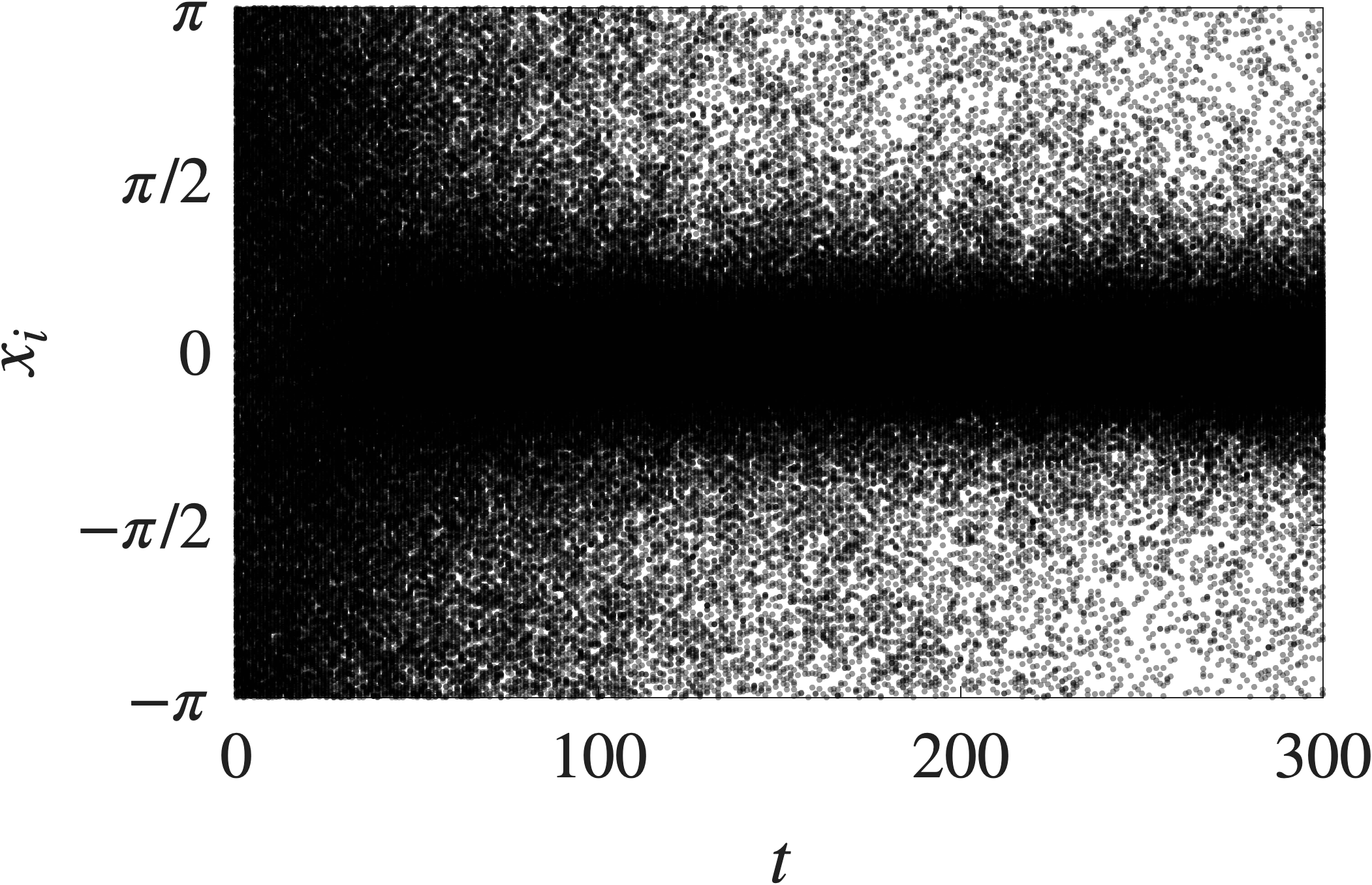}
        \caption{}
        \label{fig:panel_aaaa}
    \end{subfigure}
    \begin{subfigure}[t]{0.3\linewidth}
        \centering
        \includegraphics[width=\linewidth]{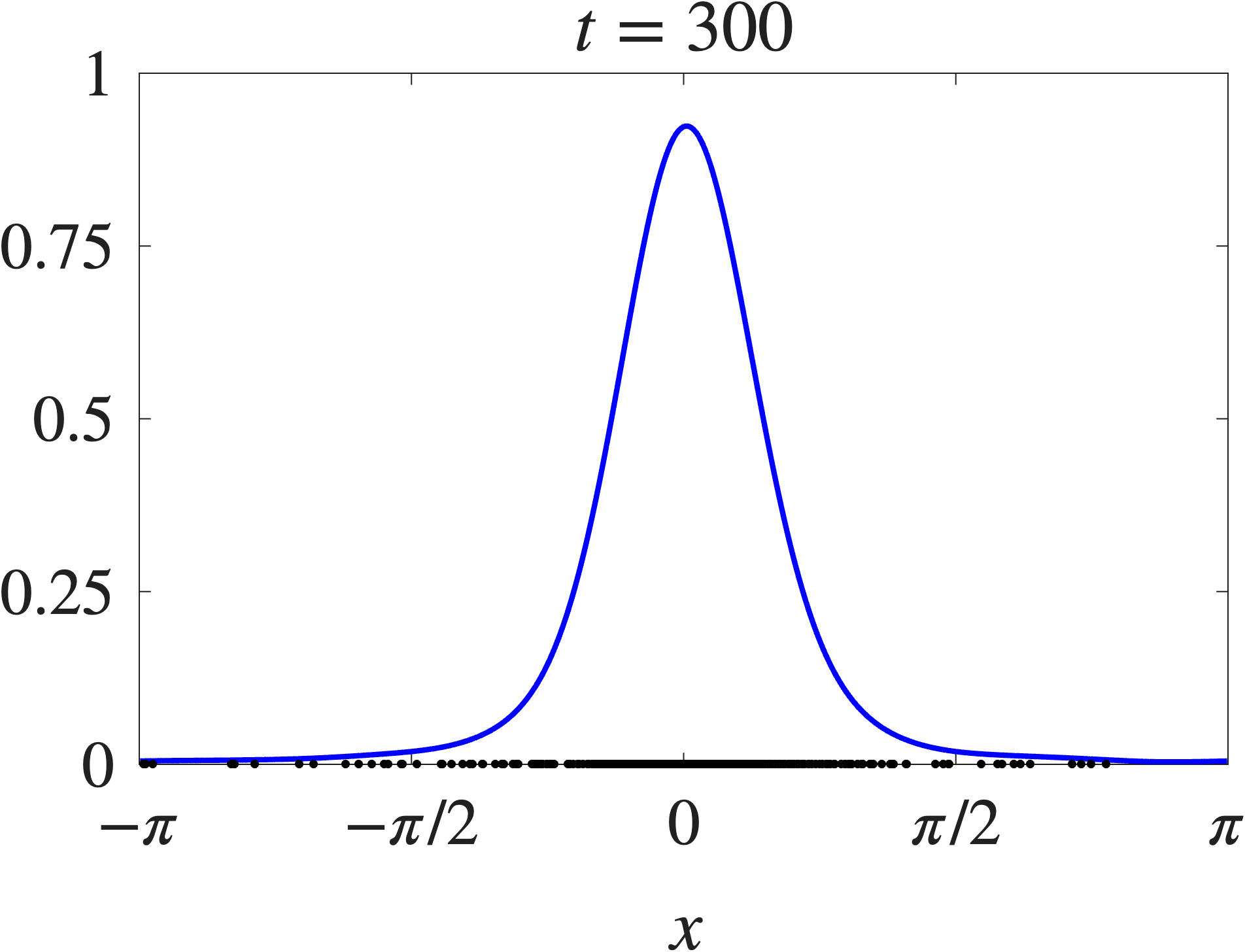}
        \caption{}
        \label{fig:panel_bbbb}
    \end{subfigure}
    \begin{subfigure}[t]{0.3\linewidth}
        \centering
        \includegraphics[width=\linewidth]{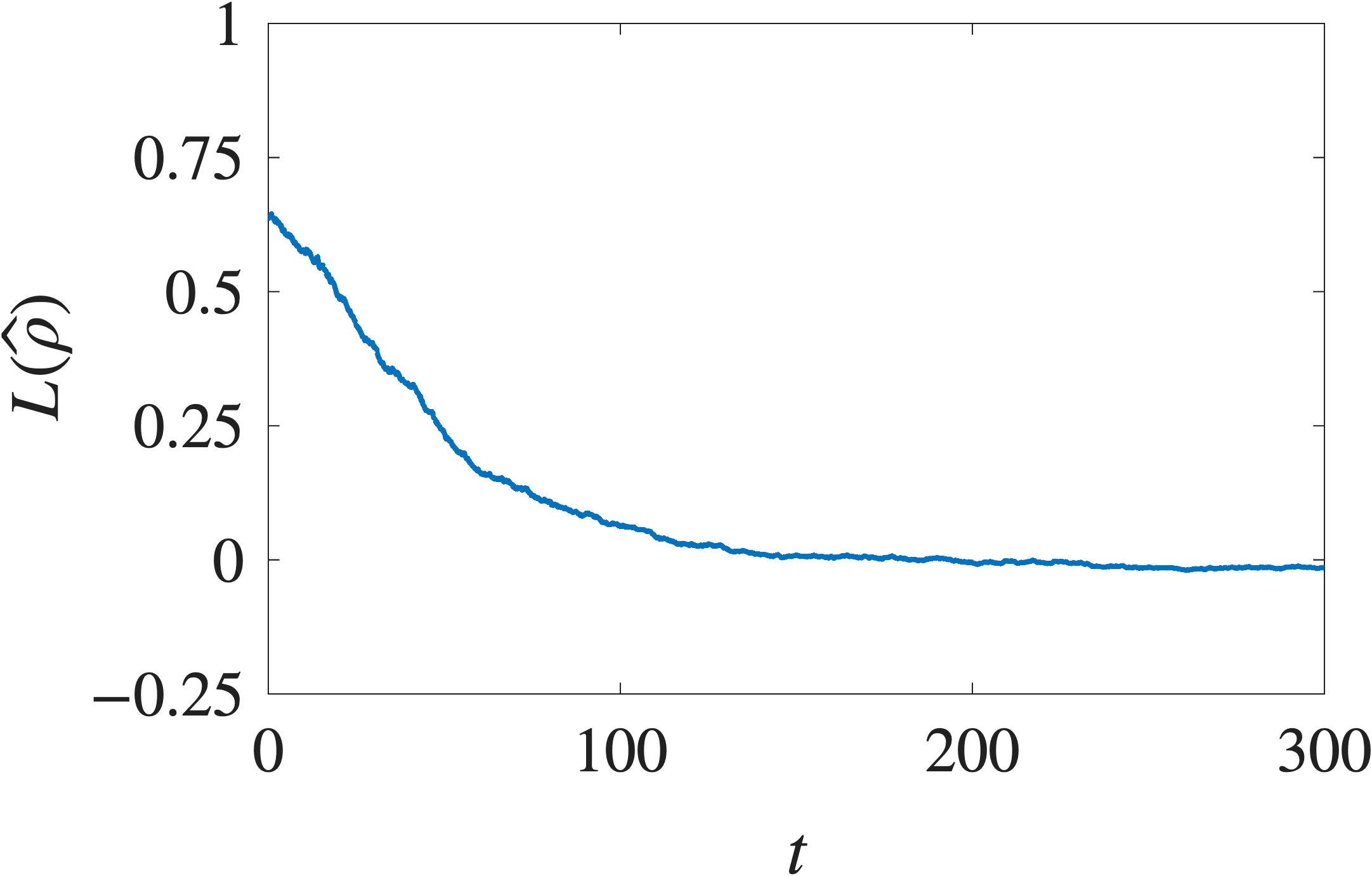}
        \caption{}
        \label{fig:panel_cccc}
    \end{subfigure}
    
    \caption{Deployment on a multi-agent system for an aggregation task. (a) Time-space plot for the agents' positions. (b) Final density: $\hat{\rho}(x, T)$. (c) Time evolution of the cost.  
    }
    \label{fig:aggregation_micro}
\end{figure*}
We first consider an aggregation task on the unit circle. Specifically, we fix the cost to optimize as \eqref{eq:agg_cost} and choose $N=1000$ agents. We sample initial positions from the uniform distribution and integrate the agents' dynamics using the Euler--Maruyama scheme with a time step $\Delta t = 0.001$. We estimate the agents' density $\hat{\rho}(x, t)$ from their positions $x_i(t)$ by combining a normalized histogram with Gaussian smoothing ($\sigma = 0.3$) via periodic convolution (FFT-based).
The resulting density is non-negative and re-normalized to integrate to one. { Gaussian smoothing introduces a trade-off between sampling variability and estimation bias. For numerical robustness, $r\log r$ is extended below $r=10^{-12}$ by its tangent, consistently in the cost and its derivative used by the controller.} Results are reported in Fig.~\ref{fig:aggregation_micro}: we show the agents' positions over time, the final density, and the time evolution of the cost. {At $T=300$, the aggregation costs in the illustrated finite-agent
and mean-field simulations differ by approximately $1.7\times10^{-3}$, showing good alignment with the macroscopic setting discussed in Sec. \ref{sec:macro_agg}}.

\subsubsection{Density control}
\begin{figure}[t]
    \centering
    \begin{subfigure}[t]{0.49\linewidth}
        \centering
        \includegraphics[width=\linewidth]{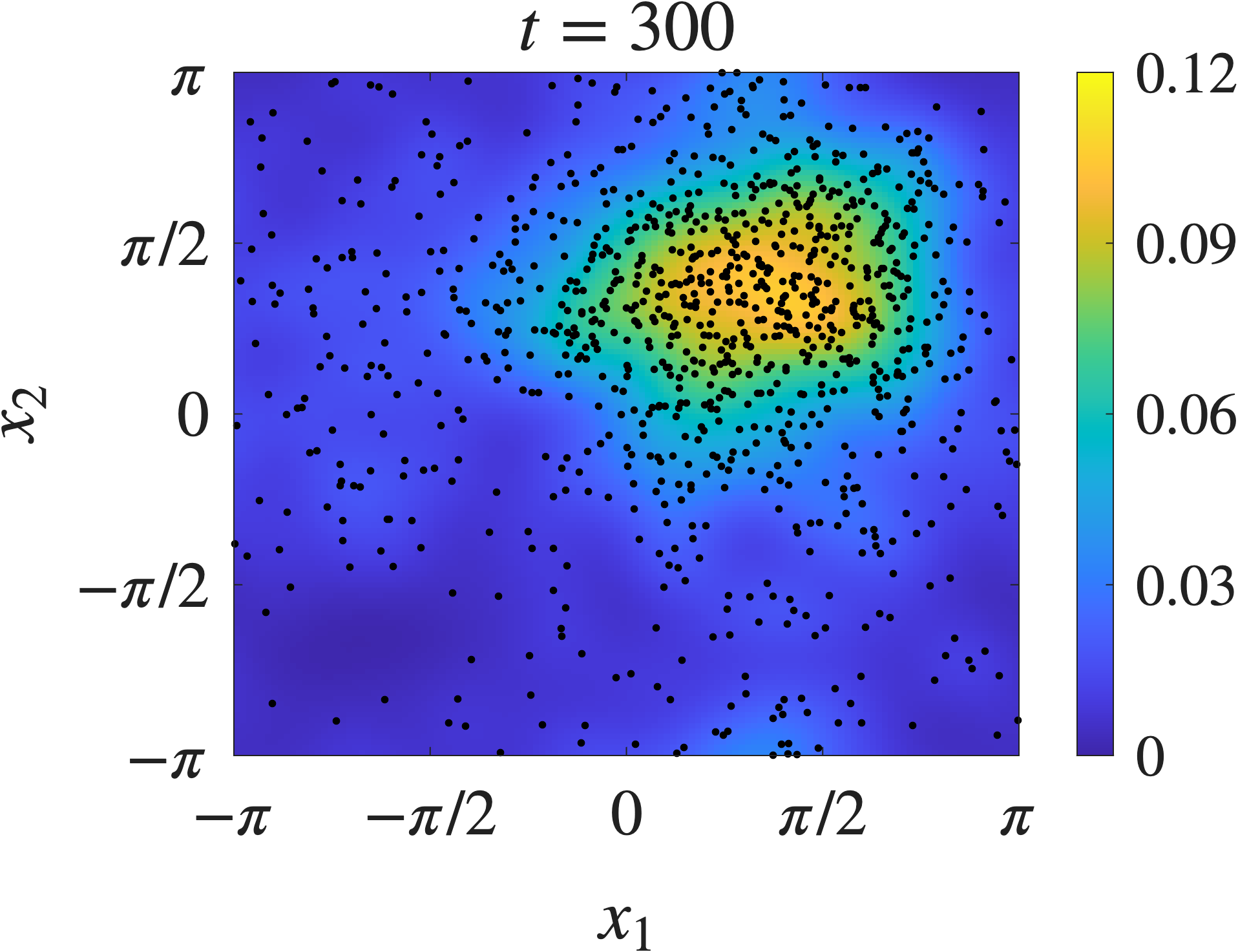}
        \caption{}
        \label{fig:panel_aaa}
    \end{subfigure}
    \begin{subfigure}[t]{0.49\linewidth}
        \centering
        \includegraphics[width=\linewidth]{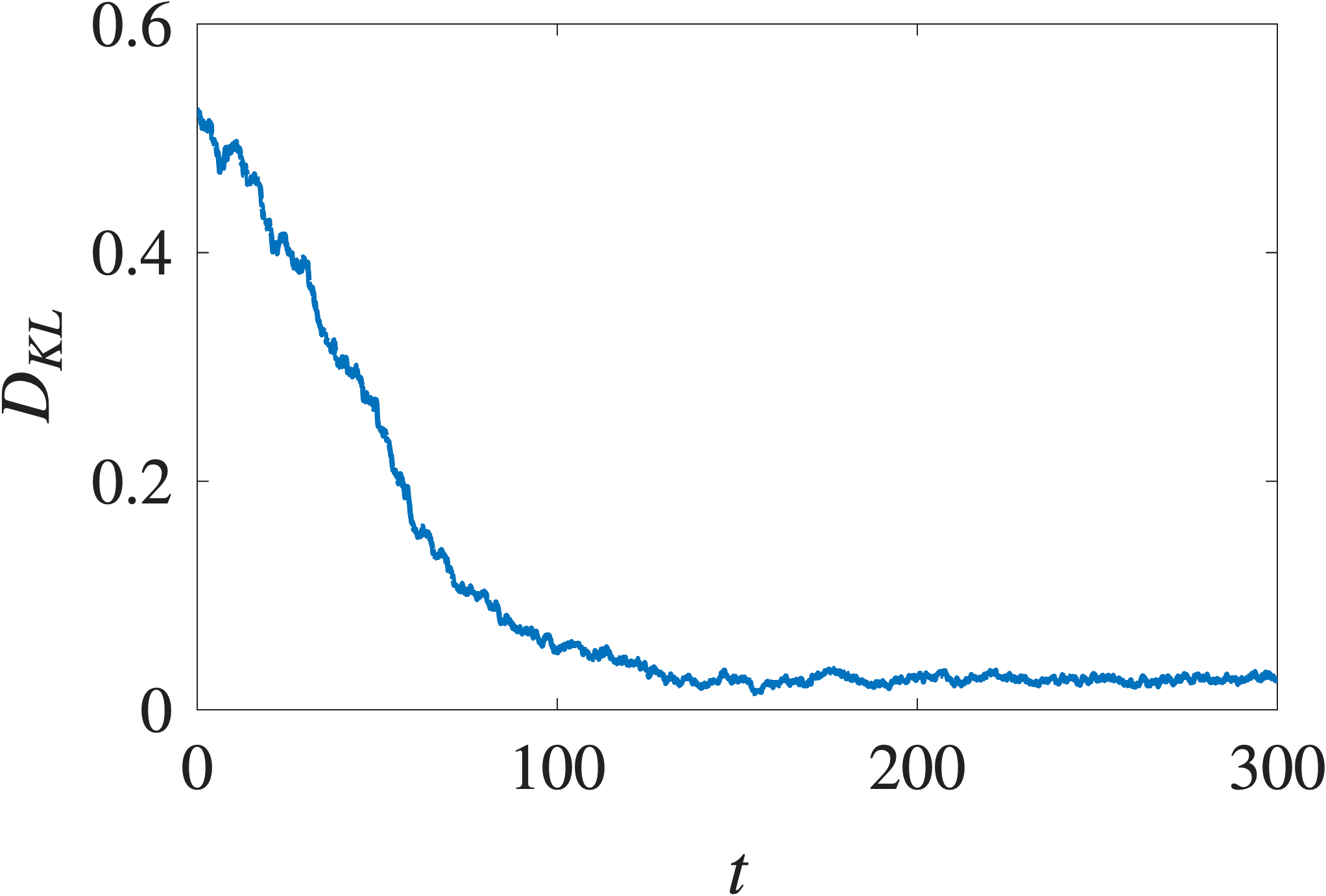}
        \caption{}
        \label{fig:panel_bbb}
    \end{subfigure}
    
    \caption{Deployment on a multi-agent system for a density regulation task. (a) Final configuration: estimated density (background) and agents' positions at $t=T$. (b) Time evolution of the cost.}
    \label{fig:regulation_micro}
\end{figure}
\begin{figure}[t]
    \centering
        \centering
        \includegraphics[width=0.6\linewidth]{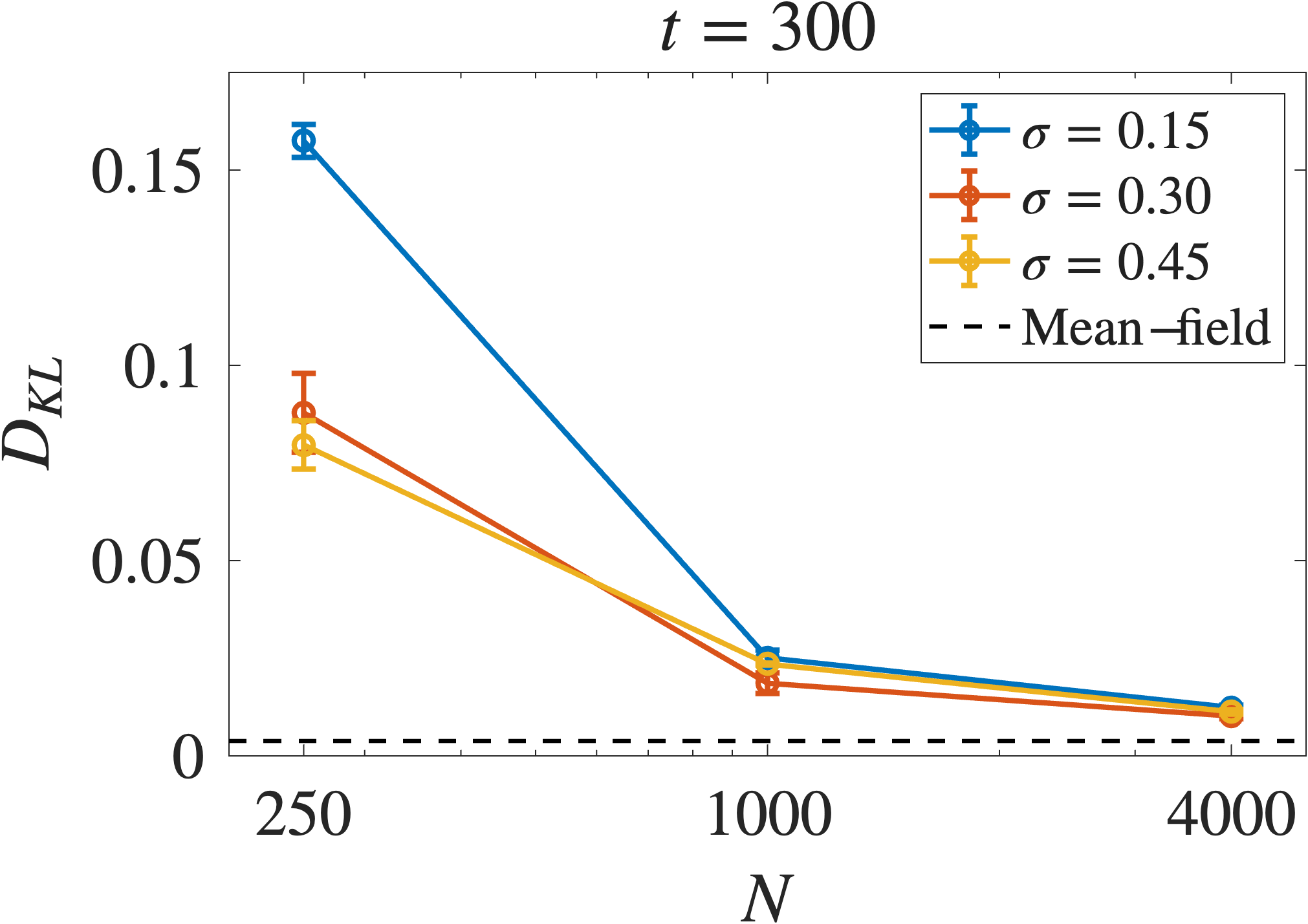}
    \caption{Deployment on a multi-agent system varying $N$ and $\sigma$: KL divergence in a 2D density regulation task.}
    \label{fig:sweep}
\end{figure}
Here, we consider the same density control problem that is discussed in Sec.~\ref{sec:density_reg_macro} (the cost to optimize is the one in \eqref{eq:dkl}) while deploying our strategy on a swarm of $N=1000$ agents moving in the periodic square. The integration in time and density estimation are performed as in the previous example. Initial positions are sampled from the uniform distribution and the density is estimated as discussed in the previous section. We report results in Fig.~\ref{fig:regulation_micro}, where we show the final time instant in terms of estimated density and agents' positions, and the time evolution of the KL divergence.

\subsubsection{Varying $N$ and $\sigma$} 
To assess how the proposed mean-field control strategy performs in finite-size swarms, we revisit the 2D density regulation scenarios with $N\in\{250, 1000, 4000\}$. For each configuration, we perform three independent simulations and report the results at $t=300$ in Fig.~\ref{fig:sweep}. Each marker represents the average over the three realizations, with error bars indicating the sample standard deviation. The dashed black lines denote the corresponding mean-field values. In particular, we report the final KL divergence for the density regulation task, for different values $\sigma$, the smoothing parameter in the density estimation procedure. Despite the different choices of $\sigma$, increasing $N$ leads to a reduction in the steady-state cost, with the finite-agent performance progressively approaching the mean-field reference.

\section{Conclusions}\label{sec:conclusions}
In this work, we present mean-field feedback optimization, a framework enabling the use of feedback optimization in the context of large sets of stochastic agents for which a microscopic steady-state map is unavailable. 

We start with an agent-based description, which we continuify into its mean-field limit, a Fokker--Planck equation describing the spatio-temporal dynamics of the distribution of agents. We develop a macroscopic control action inducing convergence towards stationary points of an optimization problem involving the swarm distribution, and assess robustness to some classes of perturbation. Such a macroscopic design is recast for finite-size multi-agent systems via density estimation and spatial collocation, constituting a micro-to-macro and a macro-to-micro bridge, respectively. Results are corroborated by numerical validations.

Despite its contributions, this work has several limitations that open promising avenues for future research. First, we considered the scenario in which control authority is delegated to all the agents in the swarm, and this is not always the case in applications, in which, for instance, leader-follower paradigms can be preferred (e.g., traffic control via autonomous vehicles, search-and-rescue operations with robotic rescuers). The application of our novel theoretical framework to such a scenario is the subject of ongoing research. Second, feedback optimization paradigms usually rest on a set of strong assumptions, among which the existence of a steady-state mapping for globally exponentially stable equilibria. We plan to relax such an assumption to assess to which extent feedback optimization can be used in more realistic settings. Despite these limitations, our contribution paves the way for autonomous optimization in mean-field settings, thus filling a relevant gap in the recent literature.

\appendices 
\section{}
\begin{theorem}\label{th:convergence_in_KL}
    We consider \eqref{eq:ls_single_integrators} and its steady-state in \eqref{eq:ss_density}. Such a steady-state solution is globally exponentially stable in relative entropy, that is
    \begin{align}\label{eq:KL_conv}
        (D_{KL}{(\rho,\bar{\rho})})_t \leq -K D_{KL}{(\rho,\bar{\rho})},
    \end{align}
    where 
    \begin{align}
    D_{KL}{(\rho,\bar{\rho})} = \int_\Omega \rho(x,t)\log\left(\frac{\rho(x,t)}{\bar{\rho}(x)}\right)\,\mathrm{d}x.
\end{align}
\end{theorem}
\begin{proof}
    The time derivative of $D_{KL}$ along the system trajectories can be expressed as (dropping explicit time dependence on time, { $\rho$ and $\bar\rho$ for simplicity})
\begin{align}\label{eq:DKL_t}
    (D_{KL})_t = \int_\Omega \rho_t\log\left(\frac{\rho}{\bar{\rho}}\right)\,\mathrm{d}x.
\end{align}
Note that the density dynamics can be rewritten as
\begin{align}\label{eq:density_dynamics_log}
    \rho_t = \nabla\cdot\left[D\rho\,\nabla\log\left(\frac{\rho}{\bar{\rho}}\right)\right],
\end{align}
with $\bar{\rho}$ coming from \eqref{eq:ss_density}\footnote{This is straightforward as
\begin{align*}
    \log\left(\frac{\rho}{\bar{\rho}}\right) = \log(\rho) - \log(\bar{\rho}) = \log(\rho) -\log(A) +\frac{\phi}{D},
\end{align*}
where we used \eqref{eq:ss_density}. Hence
\begin{align*}
    \nabla \log\left(\frac{\rho}{\bar{\rho}}\right) = \frac{\nabla(\rho)}{\rho}+\frac{\nabla\phi}{D}.
\end{align*}
Substituting this into \eqref{eq:density_dynamics_log} yields \eqref{eq:macro_dyn} with a time-invariant input.
}. Substituting \eqref{eq:density_dynamics_log} into \eqref{eq:DKL_t} yields
\begin{align}
    (D_{KL})_t = \int_\Omega \nabla\cdot\left[D\rho\,\nabla\log\left(\frac{\rho}{\bar{\rho}}\right)\right] \log\left(\frac{\rho}{\bar{\rho}}\right)\,\mathrm{d}x.
\end{align}
Applying integration by parts (i.e., the divergence theorem) yields
\begin{align}
    (D_{KL})_t = &\int_{\partial\Omega}\left[\log\left(\frac{\rho}{\bar{\rho}}\right)\left(D\rho\,\nabla\log\left(\frac{\rho}{\bar{\rho}}\right)\right)\right] \cdot \hat{n}\,\mathrm{d}S \notag\\&-\int_\Omega D\rho\,\left(\nabla\log\left(\frac{\rho}{\bar{\rho}}\right)\right)^2 \,\mathrm{d}x \notag\\= &-\int_\Omega D\rho\,\left(\nabla\log\left(\frac{\rho}{\bar{\rho}}\right)\right)^2 \,\mathrm{d}x,
\end{align}
where the integral on the boundary of $\Omega$ is 0 due to boundary conditions (either reflective or periodic). Note that 
\begin{align}
    (D_{KL})_t =  -D\int_\Omega \rho\,\left(\nabla\log\left(\frac{\rho}{\bar{\rho}}\right)\right)^2 \,\mathrm{d}x \leq 0,
\end{align}
for the positivity of $\rho$ and $D$. Moreover, the right-hand side represents the Fisher information. As $\bar{\rho}$ satisfies a log-Sobolev inequality (Poincaré and Sobolev inequalities on bounded domains, \cite[Chapter 2, Remark 2.6]{jungel2016entropy}), we can conclude \eqref{eq:KL_conv}, where $K$ represents the rate of convergence. Here $K$ is the log-Sobolev constant of $\bar{\rho}$; it is not the rate $K$ of Assumption~\ref{ass:ges_steady_states}, and it depends on $\phi$ (by the Holley--Stroock perturbation lemma it degrades at most by a factor $\exp(-\mathrm{osc}(\phi)/D)$). Depending on the properties of $\phi$, its expression can be found explicitly or needs to be estimated. By Pinsker's inequality, $\|\rho(\cdot,t)-\bar{\rho}\|_1\leq\sqrt{2D_{KL}(t)}$, so the result implies exponential convergence in $\mathcal{L}^1(\Omega)$ (i.e., in total variation).
\end{proof}

\section*{References}
\bibliographystyle{IEEEtran}
\bibliography{references}

@inproceedings{menta2018stability,
  title={Stability of dynamic feedback optimization with applications to power systems},
  author={Menta, Sandeep and Hauswirth, Adrian and Bolognani, Saverio and Hug, Gabriela and D{\"o}rfler, Florian},
  booktitle={2018 56th Annual allerton conference on communication, control, and computing (allerton)},
  pages={136--143},
  year={2018},
  organization={IEEE}
}

@article{cothren2026online,
  title={Online feedback optimization and singular perturbation via contraction theory},
  author={Cothren, Liliaokeawawa and Bullo, Francesco and Dall’Anese, Emiliano},
  journal={SIAM Journal on Control and Optimization},
  volume={64},
  number={3},
  pages={1482--1506},
  year={2026},
  publisher={SIAM}
}

@article{qin2026distributed,
  title={Distributed Resource Allocation for Nonlinear Multi-Agent Systems via Feedback Optimization},
  author={Qin, Zhengyan and Liu, Lu and Jiang, Zhong-Ping and Lam, James and Feng, Gang},
  journal={IEEE Transactions on Automatic Control},
  year={2026},
  publisher={IEEE}
}

@article{bianchin2026feedback,
  title={Feedback optimization of dynamical systems in time-varying environments: An internal model principle approach},
  author={Bianchin, Gianluca and Van Scoy, Bryan},
  journal={IEEE Transactions on Automatic Control},
  year={2026},
  publisher={IEEE}
}

@inproceedings{liu2024extremum,
  title={Extremum seeking and adaptive dynamic programming for distributed feedback optimization},
  author={Liu, Tong and Krsti{\'c}, Miroslav and Jiang, Zhong-Ping},
  booktitle={2024 IEEE 63rd Conference on Decision and Control (CDC)},
  pages={7662--7667},
  year={2024},
  organization={IEEE}
}

@article{behrendt2024distributed,
  title={Distributed asynchronous discrete-time feedback optimization},
  author={Behrendt, Gabriel and Longmire, Matthew and Bell, Zachary I and Hale, Matthew},
  journal={IEEE Transactions on Automatic Control},
  volume={70},
  number={6},
  pages={3968--3983},
  year={2024},
  publisher={IEEE}
}

@article{huang2025sequential,
  title={Sequential feedback optimization with application to wind farm control},
  author={Huang, Shijie and Grammatico, Sergio},
  journal={arXiv preprint arXiv:2507.15127},
  year={2025}
}

@article{tang2026separation,
  title={A Separation Principle for Stochastic Feedback Optimization},
  author={Tang, Michael and Abdelgalil, Mahmoud and Poveda, Jorge I},
  journal={IEEE Control Systems Letters},
  volume={10},
  pages={991--996},
  year={2026},
  publisher={IEEE}
}

@article{lauand2026online,
  title={Online Feedback Optimization for Constrained Stochastic Problems with Decision-Dependent Distributions},
  author={Lauand, Caio Kalil and Dall’Anese, Emiliano},
  journal={IEEE Control Systems Letters},
  year={2026},
  publisher={IEEE}
}

@article{colombino2019online,
  title={Online optimization as a feedback controller: Stability and tracking},
  author={Colombino, Marcello and Dall’Anese, Emiliano and Bernstein, Andrey},
  journal={IEEE Transactions on Control of Network Systems},
  volume={7},
  number={1},
  pages={422--432},
  year={2019},
  publisher={IEEE}
}

@article{lawrence2020linear,
  title={Linear-convex optimal steady-state control},
  author={Lawrence, Liam SP and Simpson-Porco, John W and Mallada, Enrique},
  journal={IEEE Transactions on Automatic Control},
  volume={66},
  number={11},
  pages={5377--5384},
  year={2020},
  publisher={IEEE}
}

@article{hauswirth2020timescale,
  title={Timescale separation in autonomous optimization},
  author={Hauswirth, Adrian and Bolognani, Saverio and Hug, Gabriela and D{\"o}rfler, Florian},
  journal={IEEE Transactions on Automatic Control},
  volume={66},
  number={2},
  pages={611--624},
  year={2020},
  publisher={IEEE}
}

@article{bianchin2021time,
  title={Time-varying optimization of LTI systems via projected primal-dual gradient flows},
  author={Bianchin, Gianluca and Cort{\'e}s, Jorge and Poveda, Jorge I and Dall’Anese, Emiliano},
  journal={IEEE Transactions on Control of Network Systems},
  volume={9},
  number={1},
  pages={474--486},
  year={2021},
  publisher={IEEE}
}

@article{hauswirth2021optimization,
	title={Optimization algorithms as robust feedback controllers},
  author={Hauswirth, Adrian and He, Zhiyu and Bolognani, Saverio and Hug, Gabriela and D{\"o}rfler, Florian},
  journal={Annual Reviews in Control},
  volume={57},
  pages={100941},
  year={2024},
  publisher={Elsevier}
}

@article{chen2023online,
  title={Online regulation of dynamical systems to solutions of constrained optimization problems},
  author={Chen, Yiting and Cothren, Liliaokeawawa and Cort{\'e}s, Jorge and Dall’Anese, Emiliano},
  journal={IEEE Control Systems Letters},
  volume={7},
  pages={3789--3794},
  year={2023},
  publisher={IEEE}
}

@article{belgioioso2024online,
  title={Online feedback equilibrium seeking},
  author={Belgioioso, Giuseppe and Liao-McPherson, Dominic and de Badyn, Mathias Hudoba and Bolognani, Saverio and Smith, Roy S and Lygeros, John and D{\"o}rfler, Florian},
  journal={IEEE Transactions on Automatic Control},
  volume={70},
  number={1},
  pages={203--218},
  year={2024},
  publisher={IEEE}
}

@article{dall2016optimal,
  title={Optimal power flow pursuit},
  author={Dall'Anese, Emiliano and Simonetto, Andrea},
  journal={IEEE Transactions on Smart Grid},
  volume={9},
  number={2},
  pages={942--952},
  year={2016},
  publisher={IEEE}
}

@article{bianchin2022novel,
  title={Novel use of online optimization in a mathematical model of COVID-19 to guide the relaxation of pandemic mitigation measures},
  author={Bianchin, Gianluca and Dall’Anese, Emiliano and Poveda, Jorge I and Jacobson, David and Carlton, Elizabeth J and Buchwald, Andrea G},
  journal={Scientific reports},
  volume={12},
  number={1},
  pages={4731},
  year={2022},
  publisher={Nature Publishing Group UK London}
}

@article{colot2024optimal,
  title={Optimal power flow pursuit via feedback-based safe gradient flow},
  author={Colot, Antonin and Chen, Yiting and Corn{\'e}lusse, Bertrand and Cort{\'e}s, Jorge and Dall’Anese, Emiliano},
  journal={IEEE Transactions on Control Systems Technology},
  volume={33},
  number={2},
  pages={658--670},
  year={2024},
  publisher={IEEE}
}

@article{pichierri2024multi,
    title={Multi-robot target monitoring and encirclement via triggered distributed feedback optimization},
  author={Pichierri, Lorenzo and Carnevale, Guido and Sforni, Lorenzo and Notarstefano, Giuseppe},
  journal={IEEE Transactions on Robotics},
  year={2026},
  publisher={IEEE}
}

@inproceedings{brunner2012feedback,
  title={Feedback design for multi-agent systems: A saddle point approach},
  author={Brunner, Florian David and D{\"u}rr, Hans-Bernd and Ebenbauer, Christian},
  booktitle={2012 IEEE 51st IEEE Conference on Decision and Control (CDC)},
  pages={3783--3789},
  year={2012},
  organization={IEEE}
}

@inproceedings{terpin2022distributed,
  title={Distributed feedback optimisation for robotic coordination},
  author={Terpin, Antonio and Fricker, Sylvain and Perez, Michel and de Badyn, Mathias Hudoba and D{\"o}rfler, Florian},
  booktitle={2022 American Control Conference (ACC)},
  pages={3710--3715},
  year={2022},
  organization={IEEE}
}

@article{carnevale2023nonconvex,
  title={Nonconvex distributed feedback optimization for aggregative cooperative robotics},
  author={Carnevale, Guido and Mimmo, Nicola and Notarstefano, Giuseppe},
  journal={Automatica},
  volume={167},
  pages={111767},
  year={2024},
  publisher={Elsevier}
}

@article{qin2023distributed,
  title={Distributed feedback optimization of nonlinear uncertain systems subject to inequality constraints},
  author={Qin, Zhengyan and Liu, Tengfei and Liu, Tao and Jiang, Zhong-Ping and Chai, Tianyou},
  journal={IEEE Transactions on Automatic Control},
  volume={69},
  number={6},
  pages={3989--3996},
  year={2023},
  publisher={IEEE}
}

@inproceedings{mehrnoosh2024distributed,
  title={Distributed Feedback Optimization of Linear Multi-agent Systems},
  author={Mehrnoosh, Amir and Bianchin, Gianluca},
  booktitle={Symposium on Systems Theory in Data and Optimization},
  year={2024}
}

@article{bianchin2023online,
  title={Online stochastic optimization for unknown linear systems: Data-driven controller synthesis and analysis},
  author={Bianchin, Gianluca and Vaquero, Miguel and Cortes, Jorge and Dall'Anese, Emiliano},
  journal={IEEE Transactions on Automatic Control},
  volume={69},
  number={7},
  pages={4411--4426},
  year={2023},
  publisher={IEEE}
}

@inproceedings{carnevale2025almost,
  title={Almost Sure Convergence in Feedback Optimization via Stochastic Timescale Separation},
  author={Carnevale, Guido and Notarstefano, Giuseppe},
  booktitle={2025 IEEE 64th Conference on Decision and Control (CDC)},
  pages={585--590},
  year={2025},
  organization={IEEE}
}

@article{he2025decision,
  title={Decision-dependent stochastic optimization: The role of distribution dynamics},
  author={He, Zhiyu and Bolognani, Saverio and D{\"o}rfler, Florian and Muehlebach, Michael},
  journal={arXiv preprint arXiv:2503.07324},
  year={2025}
}

@article{maffettone2025leader,
  title={Leader-follower density control of spatial dynamics in large-scale multi-agent systems},
  author={Maffettone, Gian Carlo and Boldini, Alain and Porfiri, Maurizio and di Bernardo, Mario},
  journal={IEEE Transactions on Automatic Control},
  year={2025},
  publisher={IEEE}
}

@article{brumali2025distributed,
  title={Distributed learning and optimization of a multi-agent macroscopic probabilistic model},
  author={Brumali, Riccardo and Carnevale, Guido and Notarstefano, Giuseppe},
  journal={European Journal of Control},
  pages={101332},
  year={2025},
  publisher={Elsevier}
}

@book{gardiner2004handbook,
  title={Handbook of stochastic methods},
  author={Gardiner, Crispin W and others},
  volume={3},
  year={2004},
  publisher={springer Berlin}
}

@book{jungel2016entropy,
  title={Entropy methods for diffusive partial differential equations},
  author={J{\"u}ngel, Ansgar},
  volume={804},
  year={2016},
  publisher={Springer}
}

@article{chang1970practical,
  title={A practical difference scheme for Fokker-Planck equations},
  author={Chang, JS and Cooper, G},
  journal={Journal of Computational Physics},
  volume={6},
  number={1},
  pages={1--16},
  year={1970},
  publisher={Elsevier}
}

@article{chen2023density,
  title={Density control of interacting agent systems},
  author={Chen, Yongxin},
  journal={IEEE Transactions on Automatic Control},
  volume={69},
  number={1},
  pages={246--260},
  year={2023},
  publisher={IEEE}
}

@article{fornasier2014mean,
  title={Mean-field optimal control},
  author={Fornasier, Massimo and Solombrino, Francesco},
  journal={ESAIM: Control, Optimisation and Calculus of Variations},
  volume={20},
  number={4},
  pages={1123--1152},
  year={2014},
  publisher={EDP Sciences}
}

@article{maffettone2022continuification,
  title={Continuification control of large-scale multiagent systems in a ring},
  author={Maffettone, Gian Carlo and Boldini, Alain and Di Bernardo, Mario and Porfiri, Maurizio},
  journal={IEEE Control Systems Letters},
  volume={7},
  pages={841--846},
  year={2022},
  publisher={IEEE}
}

@article{nourian2012nash,
  title={Nash, social and centralized solutions to consensus problems via mean field control theory},
  author={Nourian, Mojtaba and Caines, Peter E and Malhame, Roland P and Huang, Minyi},
  journal={IEEE Transactions on Automatic Control},
  volume={58},
  number={3},
  pages={639--653},
  year={2012},
  publisher={IEEE}
}

@article{sinigaglia2025robust,
  title={Robust optimal density control of robotic swarms},
  author={Sinigaglia, Carlo and Manzoni, Andrea and Braghin, Francesco and Berman, Spring},
  journal={Automatica},
  volume={176},
  pages={112218},
  year={2025},
  publisher={Elsevier}
}

@article{d2023controlling,
  title={Controlling complex networks with complex nodes},
  author={D’Souza, Raissa M and Di Bernardo, Mario and Liu, Yang-Yu},
  journal={Nature Reviews Physics},
  volume={5},
  number={4},
  pages={250--262},
  year={2023},
  publisher={Nature Publishing Group UK London}
}

@article{di2026multi,
  title={Multi-Scale Control of Large Agent Populations: From Density Dynamics to Individual Actuation},
  author={di Bernardo, Mario},
  journal={Proceedings of the IFAC World Congress (Busan, Corea)},
  year={2026}
}

@article{lama2024shepherding,
  title={Shepherding and herdability in complex multiagent systems},
  author={Lama, Andrea and di Bernardo, Mario},
  journal={Physical Review Research},
  volume={6},
  number={3},
  pages={L032012},
  year={2024},
  publisher={APS}
}

@article{nikitin2021continuation,
  title={A continuation method for large-scale modeling and control: from ODEs to PDE, a round trip},
  author={Nikitin, Denis and Canudas-de-Wit, Carlos and Frasca, Paolo},
  journal={IEEE Transactions on Automatic Control},
  volume={67},
  number={10},
  pages={5118--5133},
  year={2021},
  publisher={IEEE}
}

@article{fueyo2026continuum,
  title={Continuum control design for traffic flow stabilization on circular roads: A microscopic--macroscopic approach},
  author={Fueyo, S{\'e}bastien and de Wit, Carlos Canudas},
  journal={Automatica},
  volume={186},
  pages={112867},
  year={2026},
  publisher={Elsevier}
}

@article{cui2024density,
  title={Density regulation of large-scale robotic swarm using robust model predictive mean-field control},
  author={Cui, Di and Li, Huiping},
  journal={Automatica},
  volume={169},
  pages={111832},
  year={2024},
  publisher={Elsevier}
}

@article{krishnan2025distributed,
  title={Distributed online optimization for multi-agent optimal transport},
  author={Krishnan, Vishaal and Mart{\'\i}nez, Sonia},
  journal={Automatica},
  volume={171},
  pages={111880},
  year={2025},
  publisher={Elsevier}
}

@article{albi2026second,
  title={A Second-Order Numerical Scheme for Optimal Control of Nonlinear Fokker-Planck Equations and Applications in Social Dynamics},
  author={Albi, Giacomo and Calzola, Elisa},
  journal={Communications on Applied Mathematics and Computation},
  pages={1--22},
  year={2026},
  publisher={Springer}
}

@article{terpin2024dynamic,
  title={Dynamic programming in probability spaces via optimal transport},
  author={Terpin, Antonio and Lanzetti, Nicolas and D{\"o}rfler, Florian},
  journal={SIAM Journal on Control and Optimization},
  volume={62},
  number={2},
  pages={1183--1206},
  year={2024},
  publisher={SIAM}
}

@inproceedings{delle2019autonomous,
  title={Autonomous vehicles: From vehicular control to traffic control},
  author={Delle Monache, Maria Laura and Sprinkle, Jonathan and Vasudevan, Ramanarayan and Work, Daniel},
  booktitle={2019 IEEE 58th Conference on Decision and Control (CDC)},
  pages={4680--4696},
  year={2019},
  organization={IEEE}
}

@article{chen2015optimal,
  title={Optimal steering of a linear stochastic system to a final probability distribution, Part I},
  author={Chen, Yongxin and Georgiou, Tryphon T and Pavon, Michele},
  journal={IEEE Transactions on Automatic Control},
  volume={61},
  number={5},
  pages={1158--1169},
  year={2015},
  publisher={IEEE}
}

@article{chen2015optimalII,
  title={Optimal steering of a linear stochastic system to a final probability distribution, Part II},
  author={Chen, Yongxin and Georgiou, Tryphon T and Pavon, Michele},
  journal={IEEE Transactions on Automatic Control},
  volume={61},
  number={5},
  pages={1170--1180},
  year={2015},
  publisher={IEEE}
}

@article{bandyopadhyay2017probabilistic,
  title={Probabilistic and distributed control of a large-scale swarm of autonomous agents},
  author={Bandyopadhyay, Saptarshi and Chung, Soon-Jo and Hadaegh, Fred Y},
  journal={IEEE Transactions on Robotics},
  volume={33},
  number={5},
  pages={1103--1123},
  year={2017},
  publisher={IEEE}
}

@article{eren2017velocity,
  title={Velocity field generation for density control of swarms using heat equation and smoothing kernels},
  author={Eren, Utku and A{\c{c}}{\i}kme{\c{s}}e, Beh{\c{c}}et},
  journal={Proceedings of the 20th IFAC World Congress},
  volume={50},
  number={1},
  pages={9405--9411},
  year={2017},
  publisher={Elsevier}
}

@article{elamvazhuthi2020mean,
  title={Mean-field models in swarm robotics: A survey},
  author={Elamvazhuthi, Karthik and Berman, Spring},
  journal={Bioinspiration \& Biomimetics},
  volume={15},
  number={1},
  pages={015001},
  year={2020},
  publisher={IOP Publishing}
}

@article{jordan1998variational,
  title={The variational formulation of the Fokker--Planck equation},
  author={Jordan, Richard and Kinderlehrer, David and Otto, Felix},
  journal={SIAM journal on mathematical analysis},
  volume={29},
  number={1},
  pages={1--17},
  year={1998},
  publisher={SIAM}
}

@article{huang2006large,
  author  = {Huang, Minyi and Malham{\'e}, Roland P. and Caines, Peter E.},
  title   = {Large population stochastic dynamic games: closed-loop
             {McKean--Vlasov} systems and the {Nash} certainty equivalence principle},
  journal = {Communications in Information \& Systems},
  volume  = {6},
  number  = {3},
  pages   = {221--252},
  year    = {2006}
  }

@article{lasry2007mean,
  title={Mean field games},
  author={Lasry, Jean-Michel and Lions, Pierre-Louis},
  journal={Japanese journal of mathematics},
  volume={2},
  number={1},
  pages={229--260},
  year={2007},
  publisher={Springer}
}

@article{zheng2021transporting,
  title={Transporting robotic swarms via mean-field feedback control},
  author={Zheng, Tongjia and Han, Qing and Lin, Hai},
  journal={IEEE Transactions on Automatic Control},
  volume={67},
  number={8},
  pages={4170--4177},
  year={2021},
  publisher={IEEE}
}

@inproceedings{zheng2022feedback,
  title={Feedback interconnected mean-field density estimation and control},
  author={Zheng, Tongjia and Han, Qing and Lin, Hai},
  booktitle={2022 American Control Conference (ACC)},
  pages={3445--3450},
  year={2022},
  organization={IEEE}
}

@article{lama2025nonreciprocal,
  title={Nonreciprocal field theory for decision-making in multi-agent control systems},
  author={Lama, Andrea and Di Bernardo, Mario and Klapp, Sabine HL},
  journal={Nature Communications},
  volume={16},
  number={1},
  pages={8450},
  year={2025},
  publisher={Nature Publishing Group UK London}
}

@article{bolte2010characterizations,
  title={Characterizations of {\L}ojasiewicz inequalities: subgradient flows, talweg, convexity},
  author={Bolte, J{\'e}r{\^o}me and Daniilidis, Aris and Ley, Olivier and Mazet, Laurent},
  journal={Transactions of the American Mathematical Society},
  volume={362},
  number={6},
  pages={3319--3363},
  year={2010}
}

\end{document}